\documentclass[aps,prd,preprint,nofootinbib]{revtex4-1}
\usepackage{amsmath,amssymb,amsfonts}
\usepackage{bm}
\usepackage{mathrsfs}
\usepackage{physics}
\usepackage{graphicx}
\usepackage{xcolor}
\usepackage{slashed}
\usepackage[most]{tcolorbox}

\begin{document}

\title{Berry Geometry and Infrared Dynamics of QCD}

\author{J. Gamboa
}
 \email{
jorge.gamboa@usach.cl}
\affiliation{ Departamento de Física, Universidad de Santiago de Chile, Santiago, Chile
}

\begin{abstract}
We investigate the infrared sector of QCD within a
Born--Oppenheimer--Berry framework in which the geometric
response of fast quark and gluon degrees of freedom is
retained in the effective dynamics through a non-Abelian
Berry connection.
We study the resulting modification of the chromoelectric
algebra, the structure of the dressed Hilbert space,
and the renormalization-group evolution of collective
excitations and their associated gluon condensates.
The anomalous dispersion relations are discussed in
connection with infrared confinement.
A Landau--Ginzburg description is developed to analyze
the stability of the dressed vacuum and the spectrum
of its collective excitations.
Within the quadratic two-mode approximation, we derive
a spectral inequality relating the projected Berry
curvature to the energy separation between the
collective modes.
We also construct a positive Berry-covariant Hamiltonian
and study its radial spectrum analytically and numerically,
comparing the results with lattice calculations in pure
Yang--Mills theory.
A Bayesian analysis of lattice torelon energies yields
an infrared scaling exponent
$\gamma=1.845^{+0.314}_{-0.335}$ at the 95\% credibility
level, consistent with linear confinement.
Using scalar excitation energies from lattice QCD with
one dynamical quark flavor, we obtain a 95\% credible
upper bound of $\Lambda_B\lesssim520\,\mathrm{MeV}$
on the geometric infrared energy scale associated with
the projected Berry curvature within the adopted
collective model.
We assess the sensitivity of this bound to variations
in the collective gradient matrix and the choice of
Bayesian prior, and discuss the potential role of
Euclidean correlation functions in distinguishing
geometric contributions from conventional static mixing.
\end{abstract}
\maketitle

\section{Introduction}

Quantum Chromodynamics (QCD) successfully describes the
strong interaction at high energies through asymptotic
freedom. In the infrared regime, however, understanding
the vacuum structure, confinement, the mass gap, and the
spectrum of collective excitations remains a major
theoretical challenge
\cite{Wilson:1974sk,Wilson:1973jj,
Greensite:2011zz,Lucini:2004my,Athenodorou:2021wom}.

In this work, we investigate the infrared dynamics of QCD
within a Born--Oppenheimer--Berry framework
\cite{Berry:1984jv,Simon:1983mh}.
The underlying assumption is a separation of time scales
between fast quark and gluon degrees of freedom and slowly
evolving collective gauge configurations.
The adiabatic projection of the fast sector induces a
non-Abelian Berry connection \cite{Wilczek:1984dh},
through which the geometric response of the fast sector is retained in the
effective infrared dynamics.

The associated Berry curvature modifies the canonical
algebra of the chromoelectric fields, giving rise to a
structure analogous to the magnetic algebra of the
Landau problem, with the curvature defined on the space
of collective gauge configurations.
Within a scale-covariant infrared regime, we formulate
a renormalization-group description of the geometric
dressing and investigate the resulting anomalous
dispersion relations.
The corresponding scaling exponents provide a criterion
for the energetic inaccessibility of extended dressed
configurations without introducing a phenomenological
confining potential.

The renormalization-group structure motivates the
introduction of two geometric gluon condensates,
defined as expectation values of the same gauge-invariant
gluonic operator in different dressed sectors.
We examine their scale evolution and the conditions
under which the corresponding sectors are preserved
by the Berry transport and the effective Hamiltonian.

These condensates provide collective variables for a
Landau--Ginzburg reconstruction of the infrared vacuum.
We investigate the stability of the equilibrium
configuration and the influence of the projected Berry
curvature on its collective excitation spectrum.
Within the quadratic two-mode approximation, the curvature
redistributes the excitation energies while preserving
their product at fixed stiffness and inertia.
We derive a spectral inequality that relates the energy
separation between the collective modes to a geometric
infrared energy scale, denoted by $\Lambda_B$.

A complementary description is developed in terms of a
positive Berry-covariant Hamiltonian.
Its radial realization provides an analytical lower bound
for the excitation gap and admits an exact solution in
the Gaussian limit.
Away from this limit, the spectrum is investigated through
a Rayleigh--Ritz construction and numerical diagonalization.

The connection with nonperturbative QCD is explored
through three lattice comparisons.
We first use the continuum pure Yang--Mills spectrum
as a reference for the organization of the collective
excitation energies.
Since the present construction retains the geometric
response of both quark and gluon degrees of freedom,
quantitative agreement with pure Yang--Mills theory
is not assumed.

We subsequently investigate the infrared scaling behavior
of extended dressed configurations using lattice torelon
energies.
A phenomenological matching to the anomalous dispersion
relations allows us to estimate the corresponding scaling
exponent and infrared energy scale through Bayesian
inference.

Finally, scalar excitation energies from lattice QCD
with dynamical fermions are used to constrain the
geometric infrared energy scale $\Lambda_B$.
We examine the interplay between static mixing and
Berry-induced contributions, the sensitivity of the
inferred bound to the collective gradient matrix and
the choice of Bayesian prior, and the potential role
of Euclidean correlation functions in distinguishing
these contributions.

The two infrared scales characterize different aspects
of the effective dynamics: the scaling behavior of
extended dressed configurations and the geometric
contribution to the collective excitation spectrum.
Their possible relation is not established in the
present work.

The paper is organized as follows.
Section II develops the Born--Oppenheimer--Berry
formulation and its infrared scaling properties.
Sections III and IV discuss the geometric gluon
condensates and the dressed Hilbert space.
Section V introduces the Landau--Ginzburg reconstruction
and derives the geometric spectral relations.
Section VI develops the positive Berry-covariant
Hamiltonian, and Sec.~VII investigates its spectrum
and its relation to pure Yang--Mills lattice results.
Section VIII examines infrared scaling using lattice
torelon energies.
Section IX presents the Bayesian constraints on the
geometric infrared energy scale and discusses the
Euclidean correlation functions.
Section X contains our conclusions.

\section{Born--Oppenheimer--Berry effective theory
and geometric infrared dynamics}
\label{sec:BOB}

We develop an effective description of infrared QCD
based on the adiabatic separation of quark and gluon
degrees of freedom.
The resulting Berry curvature modifies the canonical
structure of the collective gauge fields and their
dispersion relations.
We then formulate the corresponding renormalization-group
evolution and examine its implications for infrared
confinement.

\subsection{Adiabatic projection and the effective action}

The Born--Oppenheimer--Berry (BOB) description assumes
a hierarchy between the characteristic evolution times
of the fast quark--gluon degrees of freedom and the
slow collective gauge configurations,
\begin{equation}
\tau_{\mathrm{fast}}\ll\tau_{\mathrm{IR}},
\end{equation}
rather than a weak-field expansion around the trivial
vacuum.

We decompose the gauge field as
\begin{equation}
A_\mu=A_{\mu<}+A_{\mu>},
\end{equation}
where the slow spatial configurations are described
locally on the gauge-orbit space $\mathcal A/\mathcal G$.
We introduce the collective notation
\begin{equation}
A_<^I,\qquad I=(i,a,x),
\end{equation}
with repeated collective indices implying summation
and spatial integration.

At fixed $A_<$, the instantaneous eigenstates of the
fast quark--gluon Hamiltonian satisfy
\begin{equation}
H_{\mathrm{fast}}[A_<]|n;A_<\rangle
=
E_n[A_<]|n;A_<\rangle.
\end{equation}

The adiabatic approximation consists in retaining a
subspace $\mathcal I$ of these states and neglecting
transitions to its complement.
Along a collective trajectory $A_<(t)$, we write
\begin{equation}
|\Psi(t)\rangle
=
\sum_{n\in\mathcal I}
c_n(t)|n;A_<(t)\rangle.
\end{equation}
Projection of the Schr\"odinger equation gives
\begin{equation}
i\dot c_m
=
\sum_{n\in\mathcal I}
\left[
E_n[A_<]\delta_{mn}
-\mathcal A^{mn}(t)
\right]c_n,
\end{equation}
where
\begin{equation}
\mathcal A^{mn}(t)
=
i\langle m;A_<|\partial_t|n;A_<\rangle.
\end{equation}

Since the time dependence enters through the collective
configuration,
\begin{equation}
\mathcal A^{mn}(t)
=
\mathcal A_I^{mn}[A_<]\dot A_<^I,
\end{equation}
with
\begin{equation}
\mathcal A_I^{mn}[A_<]
=
i\left\langle m;A_<\left|
\frac{\delta}{\delta A_<^I}
\right|n;A_<\right\rangle.
\end{equation}
For a multidimensional retained subspace, this
matrix-valued connection defines non-Abelian
geometric transport.

The fermionic contribution can also be identified
directly from the QCD functional integral,
\begin{equation}
Z_{\mathrm{QCD}}
=
\int[DA][D\psi][D\bar\psi]\,
e^{iS_{\mathrm{QCD}}},
\end{equation}
where
\begin{equation}
S_{\mathrm{QCD}}
=
S_{\mathrm{YM}}[A]
+
\int d^4x\,
\bar\psi(i\slashed D[A]-m)\psi.
\end{equation}
Gauge fixing and the corresponding functional
measure are understood.

Integrating out the fermions gives
\begin{equation}
Z_{\mathrm{QCD}}
=
\int[DA]\,
\det(i\slashed D[A]-m)
e^{iS_{\mathrm{YM}}[A]},
\end{equation}
with
\begin{equation}
\Gamma_F[A]
=
-i\,\mathrm{Tr}\ln(i\slashed D[A]-m).
\end{equation}

For a slowly varying background,
\begin{equation}
i\slashed D[A_<]-m
=
\gamma^0
\left(i\partial_t-H_F[A_<(t)]\right).
\end{equation}
Introducing the instantaneous orthonormal basis
\begin{equation}
H_F[A_<(t)]u_n(t,x)
=
\epsilon_n(t)u_n(t,x),
\end{equation}
\begin{equation}
\langle u_m(t)|u_n(t)\rangle=\delta_{mn},
\end{equation}
we expand the fermionic fields as
\begin{equation}
\begin{split}
\psi(t,x)&=\sum_n c_n(t)u_n(t,x),\\
\psi^\dagger(t,x)&=
\sum_n\bar c_n(t)u_n^\dagger(t,x).
\end{split}
\end{equation}

The fermionic action becomes
\begin{equation}
S_F=
\int dt\sum_{m,n}
\bar c_m
\left[
\delta_{mn}(i\partial_t-\epsilon_n)
+\mathcal A^{mn}(t)
\right]c_n,
\end{equation}
where
\begin{equation}
\mathcal A^{mn}(t)
=
i\langle u_m(t)|\partial_tu_n(t)\rangle.
\end{equation}

The connection thus arises from an exact change of
basis, whereas the adiabatic approximation enters
through the restriction to the retained states.
The geometric contribution depends on their
occupation and on the structure of the retained
subspace.

In the infrared truncation considered here, we retain
the Yang--Mills kinetic term and the geometric
contribution induced by the adiabatic projection.
For a single retained state,
\begin{equation}
S_{\mathrm{eff}}[A]
=
-\frac14\int d^4x\,
\mathrm{Tr}(F_{\mu\nu}F^{\mu\nu})
+\int_{\mathcal C}\mathcal A,
\end{equation}
where
\begin{equation}
\int_{\mathcal C}\mathcal A
=
\int dt\,\mathcal A_I(A)\dot A^I.
\end{equation}
Scalar and higher-derivative contributions generated
by the projection are not included in this truncation.

For a multidimensional retained subspace, the geometric
evolution is represented by the path-ordered operator
\begin{equation}
U(\mathcal C)
=
\mathcal P\exp
\left[
i\int_{\mathcal C}\mathcal A_I(A)dA^I
\right].
\end{equation}
Hereafter, $A$ denotes the retained collective gauge
configuration.

\subsection{Berry curvature and canonical structure}

In the temporal gauge, $A_0=0$, the chromoelectric
field is
\begin{equation}
E_i^a(x)=F_{0i}^a(x)=\dot A_i^a(x),
\end{equation}
with the residual gauge constraints understood.

The geometric contribution modifies the canonical
momentum,
\begin{equation}
\Pi_I
=
\frac{\delta L_{\mathrm{eff}}}{\delta\dot A^I}
=
E_I+\mathcal A_I(A).
\end{equation}
Consequently,
\begin{equation}
E_I=\Pi_I-\mathcal A_I(A),
\end{equation}
and canonical quantization yields
\begin{equation}
[E_I,E_J]=i\mathcal F_{IJ},
\label{eq:chromoelectric_algebra}
\end{equation}
where
\begin{equation}
\mathcal F_{IJ}
=
\frac{\delta\mathcal A_J}{\delta A^I}
-
\frac{\delta\mathcal A_I}{\delta A^J}
-i[\mathcal A_I,\mathcal A_J].
\end{equation}

The chromoelectric fields therefore become
Berry-covariant momenta on the collective
configuration space.
Their algebra is analogous to that of the Landau
problem,
\begin{equation}
[\pi_x,\pi_y]=ieB.
\end{equation}

Under the scale transformation
\begin{equation}
x\longrightarrow\lambda x,
\qquad
p\longrightarrow\lambda^{-1}p,
\end{equation}
the magnetic field scales as
\begin{equation}
B\longrightarrow\lambda^{-2}B.
\end{equation}
This geometric scaling is distinct from the
renormalization-group evolution of the electric
charge. Similarly, the scaling of the Berry dressing
need not coincide with the running of the
microscopic QCD coupling.

\subsection{Dressed Hamiltonian and infrared dispersion}

Restricting the collective dynamics to the transverse
degrees of freedom, we consider the quadratic
Hamiltonian
\begin{equation}
\begin{split}
H_{\mathrm{eff}}
=
\frac12\int\frac{d^3k}{(2\pi)^3}
\big[
&E_i^T(-k)E_i^T(k)\\
&+|k|^2A_i^T(-k)A_i^T(k)
\big].
\end{split}
\end{equation}

In collective notation,
\begin{equation}
H_{\mathrm{eff}}
=
\frac12E_IE_I
+
\frac12A^IK_{IJ}A^J,
\end{equation}
where $K_{IJ}$ is the quadratic kernel.

The canonical algebra,
\begin{equation}
[A^I,E_J]=i\delta^I_J,
\qquad
[E_I,E_J]=i\mathcal F_{IJ},
\end{equation}
gives the Heisenberg equations
\begin{equation}
\begin{split}
\dot A^I&=E_I,\\
\dot E_I&=-K_{IJ}A^J
+\frac12\{\mathcal F_{IJ},E_J\}.
\end{split}
\end{equation}
Hence,
\begin{equation}
\ddot A^I+K_{IJ}A^J
-\frac12\{\mathcal F_{IJ},\dot A^J\}=0.
\end{equation}

The curvature produces a geometric force analogous
to the Lorentz force in the Landau problem.

We linearize the dynamics around a stationary
background and assume that the projected curvature
admits a time-independent numerical representation
diagonal in momentum space.
Taking
\begin{equation}
K_{IJ}(k)=|k|^2\delta_{IJ},
\end{equation}
we obtain
\begin{equation}
\ddot A^I(k)+|k|^2A^I(k)
-\mathcal F_{IJ}(k)\dot A^J(k)=0.
\end{equation}

For normal modes
\begin{equation}
A^I(k,t)=a^I(k)e^{-i\omega t},
\end{equation}
the secular equation is
\begin{equation}
\det\left[
(|k|^2-\omega^2)\delta_{IJ}
+i\omega\mathcal F_{IJ}(k)
\right]=0.
\end{equation}

Consider a two-dimensional collective block,
\begin{equation}
\mathcal F(k)=
\begin{pmatrix}
0&B(k)\\
-B(k)&0
\end{pmatrix},
\end{equation}
where $B(k)$ defines a geometric frequency scale.
The secular equation reduces to
\begin{equation}
(|k|^2-\omega^2)^2-\omega^2B^2(k)=0.
\end{equation}
For $B(k)\geq0$, its positive-frequency solutions are
\begin{equation}
\omega_\pm(k)
=
\sqrt{|k|^2+\frac{B^2(k)}4}
\pm\frac{B(k)}2,
\label{eq:berry_dispersion}
\end{equation}
satisfying
\begin{equation}
\omega_+(k)\omega_-(k)=|k|^2.
\end{equation}

The Berry curvature therefore splits the ordinary
linear dispersion into two branches while preserving
their product.

Suppose that the projected curvature exhibits the
infrared scaling
\begin{equation}
B(k,\mu)
=
C\mu
\left(\frac{|k|}{\mu}\right)^{1-\gamma},
\end{equation}
where $C>0$ is dimensionless and $\gamma>0$.
At fixed $\mu$,
\begin{equation}
\frac{B(k,\mu)}{|k|}
=
C\left(\frac{\mu}{|k|}\right)^\gamma
\longrightarrow\infty
\end{equation}
as $|k|\to0$.

The asymptotic dispersion relations are consequently
\begin{equation}
\omega_+(k)
\simeq C\mu^\gamma|k|^{1-\gamma},
\end{equation}
and
\begin{equation}
\omega_-(k)
\simeq C^{-1}\mu^{-\gamma}|k|^{1+\gamma}.
\end{equation}

These relations illustrate the emergence of anomalous
dispersion from the Berry-modified canonical structure.
The microscopic determination of $\gamma$ requires
an explicit calculation of the projected curvature.
The lower branch remains gapless in this approximation;
its physical interpretation requires imposing the gauge
constraints and determining its gauge-invariant content.

More generally, the diagonalized collective Hamiltonian
can be expressed in normal-ordered form as
\begin{equation}
H_{\mathrm{IR}}^{\mathrm{eff}}
=
\int\frac{d^3k}{(2\pi)^3}
\sum_\lambda
\epsilon_\lambda(k)
b_\lambda^\dagger(k)b_\lambda(k),
\end{equation}
with
\begin{equation}
\epsilon_\lambda(k)
=
\hbar|k|F_{\mathrm{eff}}^{(\lambda)}(k,\mu).
\end{equation}
The dimensionless functions
$F_{\mathrm{eff}}^{(\lambda)}$ characterize the
geometric dressing of the collective modes.

\subsection{Infrared scaling and renormalization group}

We consider a scale-covariant infrared regime in
which the effective coupling is stationary,
\begin{equation}
\beta_{\mathrm{IR}}(g)
=
\mu\frac{dg}{d\mu}=0.
\end{equation}
The scale dependence of the collective observables
is then encoded in their geometric dressing.

For QCD, we retain two coupled dressing components
associated with the quark--gluon and gluon--gluon
sectors,
\begin{equation}
\mathbf F_{\mathrm{eff}}(k,\mu)
=
\begin{pmatrix}
F_{\mathrm{eff}}^{(qg)}(k,\mu)\\
F_{\mathrm{eff}}^{(gg)}(k,\mu)
\end{pmatrix}.
\end{equation}

Their scale evolution is parametrized by
\begin{equation}
\left(
\mu\frac{\partial}{\partial\mu}
-\Gamma
\right)
\mathbf F_{\mathrm{eff}}(k,\mu)=0,
\label{eq:dressing_RG}
\end{equation}
where
\begin{equation}
\Gamma=
\begin{pmatrix}
\gamma_F&\eta_{FG}\\
\eta_{GF}&\gamma_G
\end{pmatrix}.
\end{equation}
The diagonal entries characterize the individual
scaling properties, while the off-diagonal entries
describe their mixing.
The coefficients are assumed to be scale independent
in the regime considered.

Assuming that $\Gamma$ is diagonalizable with real
eigenvalues, we obtain
\begin{equation}
\begin{split}
\gamma_\pm
={}&\frac{\gamma_F+\gamma_G}{2}\\
&\pm\frac12
\sqrt{(\gamma_F-\gamma_G)^2
+4\eta_{FG}\eta_{GF}}.
\end{split}
\end{equation}

In the eigenbasis, Eq.~(\ref{eq:dressing_RG}) becomes
\begin{equation}
\left(
\mu\frac{\partial}{\partial\mu}
-\gamma_\pm
\right)
F_{\mathrm{eff}}^{(\pm)}(k,\mu)=0,
\end{equation}
whose general solution is
\begin{equation}
F_{\mathrm{eff}}^{(\pm)}(k,\mu)
=
C_\pm(k)\mu^{\gamma_\pm}.
\end{equation}

With the reference normalization
\begin{equation}
F_{\mathrm{eff}}^{(\pm)}(k,|k|)=1,
\end{equation}
we obtain
\begin{equation}
F_{\mathrm{eff}}^{(\pm)}(k,\mu)
=
\left(\frac{|k|}{\mu}\right)^{-\gamma_\pm}.
\end{equation}
The corresponding dispersion relations are
\begin{equation}
\epsilon_\pm(k)
=
\hbar\mu^{\gamma_\pm}|k|^{1-\gamma_\pm}.
\label{eq:infrared_RG_dispersion}
\end{equation}

The eigenbranches of $\Gamma$ should not be identified
a priori with the normal modes of the curvature block
in Eq.~(\ref{eq:berry_dispersion}).

At fixed $\mu$, the infrared behavior is determined
by the scaling exponents,
\begin{equation}
\lim_{|k|\to0}\epsilon_\pm(k)
=
\begin{cases}
0,&\gamma_\pm<1,\\
\hbar\mu,&\gamma_\pm=1,\\
\infty,&\gamma_\pm>1.
\end{cases}
\end{equation}

The critical value $\gamma_\pm=1$ defines a
momentum-independent excitation energy,
\begin{equation}
\epsilon_\pm(k)
=
\hbar\mu\equiv\Lambda_{\mathrm{IR}}.
\end{equation}

Associating the characteristic spatial extent of a
collective configuration with $L\sim|k|^{-1}$,
we obtain
\begin{equation}
E_{\mathrm{cloud}}^{(\pm)}(L)
\sim
\hbar\mu^{\gamma_\pm}L^{\gamma_\pm-1}.
\label{eq:extended_cloud_energy}
\end{equation}

Consequently, for $\gamma_\pm>1$,
\begin{equation}
\lim_{L\to\infty}
E_{\mathrm{cloud}}^{(\pm)}(L)
=
\infty.
\label{eq:geometric_confinement}
\end{equation}

An arbitrarily extended configuration in such a branch
cannot remain a finite-energy excitation.
This defines the geometric infrared confinement \cite{Schierholz}
criterion adopted here.

The criterion concerns the energy of extended dressed
configurations rather than the static quark--antiquark
potential.
The structure of the dressed vacuum and the spectrum
of its collective fluctuations are investigated in
the following sections.


\section{Geometric gluon condensates}
\label{sec:condensates}
The infrared scaling structure motivates a description of the dressed vacuum through the gauge-invariant gluonic operator
\begin{equation}
 O_G(x)=\mathrm{Tr}F_{\mu\nu}(x)F^{\mu\nu}(x).
\end{equation}
Its infrared expectation value is formally
\begin{equation}
 \langle O_G\rangle_{\rm IR}=\frac{\int DA\,O_G e^{iS_{\rm eff}[A]}}{\int DA\,e^{iS_{\rm eff}[A]}}.
\end{equation}
The integration is restricted to retained configurations, with geometric transport understood. Matching to the conventional SVZ condensate \cite{Shifman:1978bx} requires the full theory. We associate the two dressing eigenbranches with expectation values of the same operator,
\begin{equation}
 P_\pm(\mu)=\langle\Omega_\pm|O_G|\Omega_\pm\rangle_\mu.
\end{equation}
Introduce dual variables $\mathbf P=(P_F,P_G)^T$ and require the pairing $\mathcal I=\mathbf P^T\mathbf F_{\rm eff}$ to be RG invariant. Using the dressing equation of Sec.~II gives
\begin{equation}
 \mu\partial_\mu\mathcal I=(\mu\partial_\mu\mathbf P+\Gamma^T\mathbf P)^T\mathbf F_{\rm eff}=0,
\end{equation}
 hence, for arbitrary dressing vectors,
\begin{equation}
 (\mu\partial_\mu+\Gamma^T)\mathbf P=0.
\end{equation}
Identifying these dual variables with condensates is a matching assumption requiring renormalization of gluonic insertions. Writing $\Gamma=S\,\mathrm{diag}(\gamma_+,\gamma_-)S^{-1}$, the transformations $\widetilde F=S^{-1}\mathbf F_{\rm eff}$ and $\widetilde P=S^T\mathbf P$ preserve the pairing. In the eigenbasis,
\begin{equation}
 (\mu\partial_\mu+\gamma_\pm)P_\pm=0,
\qquad P_\pm(\mu)=P_\pm(\mu_0)(\mu/\mu_0)^{-\gamma_\pm}.
\label{eq:condensate_RG}
\end{equation}
This is scale evolution at fixed momentum, not a canonical dilatation; the reference condensates have mass dimension four. The branch invariants are
\begin{equation}
 \mathcal I_\pm=P_\pm F_{\rm eff}^{(\pm)}=P_\pm(\mu_0)(\mu_0/|k|)^{\gamma_\pm},
\end{equation}
\begin{equation}
 \mathcal J_\pm=P_\pm\epsilon_\pm=\hbar P_\pm(\mu_0)\mu_0^{\gamma_\pm}|k|^{1-\gamma_\pm}.
\end{equation}
For positive exponents, decreasing $\mu$ enhances the condensate magnitude and suppresses the excitation energy at fixed momentum. With $\Delta_\Gamma=\gamma_+-\gamma_-=\sqrt{(\gamma_F-\gamma_G)^2+4\eta_{FG}\eta_{GF}}$ and $\gamma_++\gamma_-=\mathrm{Tr}\Gamma$, nonzero reference condensates obey
\begin{equation}
 \frac{P_+(\mu)P_-(\mu)}{P_+(\mu_0)P_-(\mu_0)}=(\mu/\mu_0)^{-\mathrm{Tr}\Gamma},
\end{equation}
\begin{equation}
 \frac{P_+(\mu)/P_-(\mu)}{P_+(\mu_0)/P_-(\mu_0)}=(\mu/\mu_0)^{-\Delta_\Gamma}.
\end{equation}
The collective fields $P_a(x)$ with $\langle P_a(x)\rangle_\mu=P_a(\mu)$ provide the order parameters of Sec.~V.

\section{Geometric structure of the dressed infrared
Hilbert space}
\label{sec:dressed_Hilbert}

We now examine the geometric conditions under which
the eigenbranches of the dressing matrix $\Gamma$
admit a realization as dynamically invariant sectors
of the infrared Hilbert space.

A general dressed state can be written as
\begin{equation}
|\Psi\rangle
=
\sum_{n\in\mathcal I}
\int\mathcal DA\,
\Psi_n[A]|A\rangle\otimes|n;A\rangle,
\end{equation}
where $\Psi_n[A]$ are collective wave functionals
subject to the gauge constraints.

The configuration dependence of the instantaneous
basis induces the Berry-covariant derivative
\begin{equation}
D_I=
\frac{\delta}{\delta A^I}
-i\mathcal A_I[A].
\end{equation}
The wave functionals are therefore sections of the
adiabatic vector bundle, with curvature
\begin{equation}
[D_I,D_J]=-i\mathcal F_{IJ}.
\end{equation}

Within the quadratic approximation to the collective
kinetic energy, the infrared Hamiltonian takes the form
\begin{equation}
H_{\mathrm{IR}}
=
\frac12(-iD_I)^\dagger
G^{IJ}(A)(-iD_J)
+V_{\mathrm{BO}}(A),
\end{equation}
where $G^{IJ}$ is the positive collective kinetic
metric and $V_{\mathrm{BO}}$ contains the retained
adiabatic energy and scalar contributions generated
by the projection.
The adjoint is defined with respect to the collective
inner product and the corresponding boundary conditions.

\subsection{Spectral projectors and geometric compatibility}

For distinct eigenvalues $\gamma_+$ and $\gamma_-$,
the spectral projectors of the dressing matrix are
\begin{equation}
\mathcal P_+
=
\frac{\Gamma-\gamma_-\mathbf 1}
{\gamma_+-\gamma_-},
\end{equation}
and
\begin{equation}
\mathcal P_-
=
\frac{\gamma_+\mathbf 1-\Gamma}
{\gamma_+-\gamma_-}.
\end{equation}
They satisfy
\begin{equation}
\begin{split}
\mathcal P_\pm^2&=\mathcal P_\pm,\\
\mathcal P_+\mathcal P_-&=0,\\
\mathcal P_++\mathcal P_-&=\mathbf 1,
\end{split}
\end{equation}
and provide the spectral decomposition
\begin{equation}
\Gamma=
\gamma_+\mathcal P_+
+\gamma_-\mathcal P_-.
\end{equation}

These projectors act on the space of dressing functions
and need not be orthogonal with respect to its standard
inner product.
Their realization in the physical Hilbert space requires
an additional compatibility condition.

We assume that the retained adiabatic bundle admits
corresponding orthogonal projectors
$\widehat{\mathcal P}_\pm[A]$ satisfying
\begin{equation}
\begin{split}
\widehat{\mathcal P}_\pm^2
&=\widehat{\mathcal P}_\pm,\\
\widehat{\mathcal P}_\pm^\dagger
&=\widehat{\mathcal P}_\pm,\\
\widehat{\mathcal P}_+
\widehat{\mathcal P}_-&=0,\\
\widehat{\mathcal P}_+
+\widehat{\mathcal P}_-&=\mathbf 1.
\end{split}
\end{equation}

Preservation of the corresponding subspaces under
Berry parallel transport requires
\begin{equation}
[D_I,\widehat{\mathcal P}_\pm]=0,
\label{eq:covariant_projectors}
\end{equation}
or, equivalently,
\begin{equation}
\frac{\delta\widehat{\mathcal P}_\pm}{\delta A^I}
-i[\mathcal A_I,\widehat{\mathcal P}_\pm]=0.
\end{equation}

The Jacobi identity,
\begin{equation}
\begin{split}
[[D_I,D_J],\widehat{\mathcal P}_\pm]
={}&[D_I,[D_J,\widehat{\mathcal P}_\pm]]\\
&-[D_J,[D_I,\widehat{\mathcal P}_\pm]],
\end{split}
\end{equation}
together with Eq.~(\ref{eq:covariant_projectors}),
implies the integrability condition
\begin{equation}
[\mathcal F_{IJ},\widehat{\mathcal P}_\pm]=0.
\end{equation}
Consequently,
\begin{equation}
\widehat{\mathcal P}_+
\mathcal F_{IJ}
\widehat{\mathcal P}_-=0.
\end{equation}

The curvature is thus block diagonal with respect to
the covariantly preserved decomposition.
This condition is necessary but is not, by itself,
sufficient to establish a globally invariant
decomposition of the adiabatic bundle.

\subsection{Holonomy and invariant collective sectors}

The global geometric condition is formulated in terms
of the Berry parallel-transport operator,
\begin{equation}
U(\mathcal C)
=
\mathcal P\exp
\left(
i\int_{\mathcal C}\mathcal A_I[A]\,dA^I
\right),
\end{equation}
where $\mathcal P$ denotes path ordering.

For a path connecting configurations $A_0$ and $A_1$,
Eq.~(\ref{eq:covariant_projectors}) implies
\begin{equation}
\widehat{\mathcal P}_\pm(A_1)U(\mathcal C)
=
U(\mathcal C)\widehat{\mathcal P}_\pm(A_0).
\end{equation}
For a closed path based at $A_0$,
\begin{equation}
[U(\mathcal C),
\widehat{\mathcal P}_\pm(A_0)]=0.
\end{equation}
The holonomy consequently decomposes as
\begin{equation}
U(\mathcal C)
=
U_+(\mathcal C)\oplus U_-(\mathcal C).
\end{equation}

The geometric preservation of the collective sectors
is therefore determined by the reducibility of the
Berry holonomy.

Dynamical invariance additionally requires
\begin{equation}
\begin{split}
[G^{IJ},\widehat{\mathcal P}_\pm]&=0,\\
[V_{\mathrm{BO}},\widehat{\mathcal P}_\pm]&=0.
\end{split}
\end{equation}
Provided that the projectors preserve the operator
domains and boundary conditions, these relations imply
\begin{equation}
[H_{\mathrm{IR}},\widehat{\mathcal P}_\pm]=0.
\end{equation}

The infrared Hilbert space then decomposes as
\begin{equation}
\mathcal H_{\mathrm{IR}}
=
\mathcal H_+\oplus\mathcal H_-,
\end{equation}
where
\begin{equation}
\mathcal H_\pm
=
\widehat{\mathcal P}_\pm
\mathcal H_{\mathrm{IR}}.
\end{equation}
Accordingly,
\begin{equation}
H_{\mathrm{IR}}
=
H_{\mathrm{IR}}^{(+)}
\oplus
H_{\mathrm{IR}}^{(-)},
\end{equation}
with
\begin{equation}
H_{\mathrm{IR}}^{(\pm)}
=
H_{\mathrm{IR}}\big|_{\mathcal H_\pm}.
\end{equation}

For $|\Psi_\pm\rangle\in\mathcal H_\pm$,
the transition amplitude between the two sectors
vanishes,
\begin{equation}
\langle\Psi_-|
e^{-iH_{\mathrm{IR}}t/\hbar}
|\Psi_+\rangle=0.
\end{equation}

The sectors are thus dynamically invariant.
Their interpretation as genuine superselection
sectors additionally requires invariance under
the physical observable algebra.

\subsection{Dressed vacua and collective condensates}

Within each invariant sector, the collective
eigenstates satisfy
\begin{equation}
H_{\mathrm{IR}}^{(\pm)}
|\Psi_{n,\pm}\rangle
=
E_{n,\pm}|\Psi_{n,\pm}\rangle.
\end{equation}
When normalizable ground states exist, the
corresponding dressed vacua are defined by
\begin{equation}
H_{\mathrm{IR}}^{(\pm)}|\Omega_\pm\rangle
=
E_{0,\pm}|\Omega_\pm\rangle.
\end{equation}

The geometric gluon condensates introduced in
Sec.~III acquire the Hilbert-space representation
\begin{equation}
P_\pm(\mu)
=
\langle\Omega_\pm|
\mathcal O_G
|\Omega_\pm\rangle_\mu.
\end{equation}
Under the dual renormalization-group identification,
their scale dependence is
\begin{equation}
P_\pm(\mu)
=
P_\pm(\mu_0)
\left(\frac{\mu}{\mu_0}\right)^{-\gamma_\pm}.
\end{equation}

The preceding construction provides the conditions
under which the renormalization-group branches can
be realized as invariant sectors of the dressed
infrared Hilbert space.

In the following section, the condensates are treated
as collective order parameters for a Landau--Ginzburg
description of the infrared vacuum.
Their coupled fluctuations describe collective
deformations of the vacuum rather than quantum
transitions between the invariant sectors.
\section{Landau--Ginzburg reconstruction of the
infrared vacuum}
\label{sec:landau_ginzburg}

The geometric condensates introduced in Sec.~III
provide collective coordinates for a Landau--Ginzburg
description of the dressed infrared vacuum.
We construct an effective functional consistent with
their renormalization-group evolution and examine the
stability and excitation spectrum of the equilibrium
configuration.

The projected Berry curvature modifies the collective
dynamics without changing the static equilibrium.
We derive the corresponding spectral relations and
establish an upper bound on the geometric infrared
energy scale, providing a connection between the
Berry geometry and lattice spectroscopic observables.

\subsection{Equilibrium configuration and vacuum stability}

The homogeneous equilibrium condensates are determined
by the renormalization-group evolution,
\begin{equation}
P_a^{(0)}(\mu)
=
P_a(\mu_0)
\left(\frac{\mu}{\mu_0}\right)^{-\gamma_a},
\qquad a=\pm.
\end{equation}

At fixed $\mu$, we introduce slowly varying real
collective fields $P_a(x)$ and consider the static
energy functional
\begin{equation}
\mathcal F[P]
=
\int d^3x
\left[
f(P_+,P_-;\mu)
+\frac12G_{ab}(\mu)
\nabla P_a\cdot\nabla P_b
+\cdots
\right],
\end{equation}
where $G_{ab}$ is a real symmetric matrix.

We approximate the local potential by
\begin{equation}
\begin{split}
f(P_+,P_-;\mu)
={}&
\frac{\kappa}{2}(P_+^2+P_-^2)
+\kappa bP_+P_-\\
&+a_+(\mu)P_+
+a_-(\mu)P_-,
\end{split}
\end{equation}
where $\kappa>0$ has mass dimension minus four and
$b$ is a dimensionless static mixing parameter.
The latter is independent of the off-diagonal
entries of the dressing matrix $\Gamma$.

The stationarity condition
\begin{equation}
\left.
\frac{\partial f}{\partial P_a}
\right|_{P=P^{(0)}}=0
\end{equation}
determines the linear coefficients,
\begin{equation}
a_\pm(\mu)
=
-\kappa
\left[
P_\pm^{(0)}(\mu)
+bP_\mp^{(0)}(\mu)
\right].
\end{equation}
Using the RG evolution of the condensates,
\begin{equation}
\begin{split}
a_\pm(\mu)
={}&
-\kappa P_\pm(\mu_0)
\left(\frac{\mu}{\mu_0}\right)^{-\gamma_\pm}\\
&-\kappa bP_\mp(\mu_0)
\left(\frac{\mu}{\mu_0}\right)^{-\gamma_\mp}.
\end{split}
\end{equation}

The stability of the equilibrium configuration is
determined by the Hessian
\begin{equation}
K_{ab}
=
\left.
\frac{\partial^2 f}
{\partial P_a\partial P_b}
\right|_{P=P^{(0)}},
\end{equation}
which takes the form
\begin{equation}
K=
\kappa
\begin{pmatrix}
1&b\\
b&1
\end{pmatrix}.
\label{eq:collective_stiffness}
\end{equation}
Its eigenvalues are
\begin{equation}
\lambda_\pm=\kappa(1\pm b).
\end{equation}
For $\kappa>0$, the equilibrium configuration is a
strict minimum if and only if
\begin{equation}
|b|<1.
\label{eq:vacuum_stability}
\end{equation}

The RG evolution determines the position of the
minimum in condensate space, while its local
curvature remains unchanged at fixed $\kappa$
and $b$.

\subsection{Collective fluctuations and the energy gap}

We expand the condensates around equilibrium,
\begin{equation}
P_a(x,t)
=
P_a^{(0)}(\mu)+\varphi_a(x,t).
\end{equation}

Assuming a local second-order description of the
collective dynamics, the quadratic action is
\begin{equation}
S_{\mathrm{coll}}^{(2)}
=
\frac12\int dt\,d^3x
\big[
I_{ab}^{(\nu)}
\dot\varphi_a\dot\varphi_b-G_{ab}\nabla\varphi_a\cdot\nabla\varphi_b-K_{ab}\varphi_a\varphi_b
\big],
\end{equation}
where $I^{(\nu)}$ is the collective inertia matrix
in the Berry sector $\nu$.
We assume that $I^{(\nu)}$ is real, symmetric,
and positive definite, while $G$ is positive
semidefinite.

The fields $\varphi_a$ describe collective
deformations of the vacuum rather than transitions
between the invariant Hilbert-space sectors
introduced in Sec.~IV.

The linearized equations of motion are
\begin{equation}
I_{ab}^{(\nu)}\ddot\varphi_b
-G_{ab}\nabla^2\varphi_b
+K_{ab}\varphi_b=0.
\end{equation}
For normal modes
\begin{equation}
\varphi_a(x,t)
=
v_a e^{i(k\cdot x-\omega t)},
\end{equation}
the dispersion relations follow from
\begin{equation}
\det
\left[
K+|k|^2G-\omega^2I^{(\nu)}
\right]=0.
\label{eq:collective_secular_static}
\end{equation}

In the isotropic inertia approximation,
\begin{equation}
I_{ab}^{(\nu)}=I_\nu\delta_{ab},
\qquad 0<I_\nu<\infty,
\end{equation}
the zero-momentum frequencies are
\begin{equation}
\omega_\pm^2(0)
=
\frac{\kappa(1\pm b)}{I_\nu}.
\end{equation}

Introducing the normal coordinates
\begin{equation}
\Phi_s=
\frac{\varphi_++\varphi_-}{\sqrt2},
\qquad
\Phi_a=
\frac{\varphi_+-\varphi_-}{\sqrt2},
\end{equation}
the quadratic potential becomes
\begin{equation}
f^{(2)}
=
\frac{\kappa}{2}(1+b)\Phi_s^2
+
\frac{\kappa}{2}(1-b)\Phi_a^2.
\end{equation}
The corresponding excitation energies are
\begin{equation}
\begin{split}
\Delta_s&=
\hbar\sqrt{\frac{\kappa(1+b)}{I_\nu}},\\
\Delta_a&=
\hbar\sqrt{\frac{\kappa(1-b)}{I_\nu}}.
\end{split}
\end{equation}
The lowest collective excitation energy is therefore
\begin{equation}
\Delta_\nu
=
\hbar
\sqrt{\frac{\kappa(1-|b|)}{I_\nu}}.
\label{eq:collective_static_gap}
\end{equation}

A finite collective gap follows from the strict
stability of the vacuum and the positivity and
finiteness of its inertia.

\subsection{General inertia matrix and spectral bounds}

The existence of a collective gap is not restricted
to the isotropic inertia approximation.
Consider
\begin{equation}
I^{(\nu)}
=
\begin{pmatrix}
I_+&I_c\\
I_c&I_-
\end{pmatrix},
\end{equation}
with
\begin{equation}
I_+>0,\qquad
I_->0,\qquad
I_+I_--I_c^2>0.
\end{equation}

At zero momentum, the secular equation becomes
\begin{equation}
\begin{split}
0={}&
(I_+I_--I_c^2)\omega^4\\
&-\kappa(I_++I_--2bI_c)\omega^2\\
&+\kappa^2(1-b^2).
\end{split}
\end{equation}

Defining
\begin{equation}
\begin{split}
D_\nu&=I_+I_--I_c^2,\\
\mathcal T_\nu&=
\kappa(I_++I_--2bI_c),
\end{split}
\end{equation}
we obtain
\begin{equation}
\omega_\pm^2(0)
=
\frac{
\mathcal T_\nu
\pm
\sqrt{\mathcal T_\nu^2
-4D_\nu\kappa^2(1-b^2)}
}{2D_\nu}.
\end{equation}
The collective gap is
\begin{equation}
\Delta_\nu
=
\hbar
\left[
\frac{
\mathcal T_\nu
-
\sqrt{\mathcal T_\nu^2
-4D_\nu\kappa^2(1-b^2)}
}{2D_\nu}
\right]^{1/2}.
\end{equation}

A lower bound follows from the generalized
Rayleigh quotient,
\begin{equation}
\omega_{\min}^2(0)
=
\min_{v\neq0}
\frac{v^TKv}{v^TI^{(\nu)}v}.
\end{equation}
Since
\begin{equation}
v^TKv
\geq
\kappa(1-|b|)v^Tv
\end{equation}
and
\begin{equation}
v^TI^{(\nu)}v
\leq
\lambda_{\max}(I^{(\nu)})v^Tv,
\end{equation}
we obtain
\begin{equation}
\Delta_\nu
\geq
\hbar
\sqrt{
\frac{\kappa(1-|b|)}
{\lambda_{\max}(I^{(\nu)})}
}
>0.
\label{eq:general_collective_gap}
\end{equation}

Moreover, the positive semidefiniteness of $G$
implies
\begin{equation}
v^T(K+|k|^2G)v\geq v^TKv.
\end{equation}
Thus, in the absence of the Berry term, the lowest
frequency is attained at zero momentum, and
Eq.~(\ref{eq:general_collective_gap}) bounds the
entire two-mode spectrum.

\subsection{Berry curvature and collective dynamics}

Assuming that the condensate coordinates admit a
local embedding into the retained gauge configuration
space, the induced Berry connection is
\begin{equation}
\mathcal A_a^{(\nu)}(P)
=
\mathcal A_I^{(\nu)}[A(P)]
\frac{\partial A^I}{\partial P_a}.
\end{equation}
Its curvature is
\begin{equation}
\begin{split}
\mathcal F_{ab}^{(\nu)}
={}&
\frac{\partial\mathcal A_b^{(\nu)}}{\partial P_a}
-
\frac{\partial\mathcal A_a^{(\nu)}}{\partial P_b}\\
&-i[
\mathcal A_a^{(\nu)},
\mathcal A_b^{(\nu)}
],
\end{split}
\end{equation}
or, equivalently,
\begin{equation}
\mathcal F_{ab}^{(\nu)}
=
\mathcal F_{IJ}^{(\nu)}
\frac{\partial A^I}{\partial P_a}
\frac{\partial A^J}{\partial P_b}.
\label{eq:projected_berry_curvature}
\end{equation}

We consider a sector in which the projected curvature
admits an effective Abelian representation near
equilibrium.
Its independent component, including the normalization
appropriate to the collective action density, is
denoted by
\begin{equation}
B_\nu
=
\left.
\mathcal F_{+-}^{(\nu)}
\right|_{P=P^{(0)}}.
\end{equation}

Expanding the geometric contribution around equilibrium
and discarding total derivatives gives
\begin{equation}
\mathcal L_B^{(2)}
=
\frac{B_\nu}{2}
\left(
\varphi_+\dot\varphi_-
-\varphi_-\dot\varphi_+
\right).
\end{equation}

A nonvanishing $B_\nu$ must be compatible with the
symmetries of the retained sector.
In particular, unbroken time-reversal symmetry acting
trivially on both condensate coordinates forbids this
term within a single invariant sector.

The extended quadratic action becomes
\begin{equation}
S_{\mathrm{coll}}^{(2)}
=
\frac12\int dt\,d^3x
\big[
I_{ab}^{(\nu)}
\dot\varphi_a\dot\varphi_b-G_{ab}\nabla\varphi_a\cdot\nabla\varphi_b-K_{ab}\varphi_a\varphi_b+B_\nu
(\varphi_+\dot\varphi_-
-\varphi_-\dot\varphi_+)
\big].
\end{equation}

Introducing the antisymmetric matrix
\begin{equation}
C^{(\nu)}
=
\begin{pmatrix}
0&B_\nu\\
-B_\nu&0
\end{pmatrix},
\end{equation}
the equations of motion become
\begin{equation}
I_{ab}^{(\nu)}\ddot\varphi_b
-C_{ab}^{(\nu)}\dot\varphi_b
-G_{ab}\nabla^2\varphi_b
+K_{ab}\varphi_b=0.
\end{equation}
The corresponding secular equation is
\begin{equation}
\det
\left[
K+|k|^2G-\omega^2I^{(\nu)}
+i\omega C^{(\nu)}
\right]=0.
\label{eq:berry_collective_secular}
\end{equation}

For isotropic inertia and zero momentum,
\begin{equation}
\det
\begin{pmatrix}
\kappa-I_\nu\omega^2&
\kappa b+i\omega B_\nu\\
\kappa b-i\omega B_\nu&
\kappa-I_\nu\omega^2
\end{pmatrix}
=0,
\end{equation}
which yields
\begin{equation}
\begin{split}
0={}&I_\nu^2\omega^4
-(2\kappa I_\nu+B_\nu^2)\omega^2\\
&+\kappa^2(1-b^2).
\end{split}
\label{eq:berry_collective_polynomial}
\end{equation}

Defining
\begin{equation}
X_\nu=2\kappa I_\nu+B_\nu^2
\end{equation}
and
\begin{equation}
Y_\nu
=
B_\nu^4+4\kappa I_\nu B_\nu^2
+4\kappa^2I_\nu^2b^2,
\end{equation}
we obtain
\begin{equation}
\omega_\pm^2(0)
=
\frac{X_\nu\pm\sqrt{Y_\nu}}{2I_\nu^2}.
\end{equation}
The corresponding collective gap is
\begin{equation}
\Delta_\nu
=
\hbar
\left[
\frac{X_\nu-\sqrt{Y_\nu}}{2I_\nu^2}
\right]^{1/2}.
\label{eq:berry_collective_gap}
\end{equation}

Since
\begin{equation}
X_\nu^2-Y_\nu
=
4\kappa^2I_\nu^2(1-b^2),
\end{equation}
both frequencies remain strictly positive for
$\kappa>0$, $|b|<1$, finite positive $I_\nu$,
and finite $B_\nu$.
The Berry curvature therefore modifies the
excitation spectrum without altering the static
stability condition.

\subsection{Geometric spectral relations and critical behavior}

Equation~(\ref{eq:berry_collective_polynomial})
implies
\begin{equation}
\omega_+^2(0)\omega_-^2(0)
=
\frac{\kappa^2(1-b^2)}{I_\nu^2},
\end{equation}
and
\begin{equation}
\omega_+^2(0)+\omega_-^2(0)
=
\frac{2\kappa}{I_\nu}
+\frac{B_\nu^2}{I_\nu^2}.
\end{equation}

In terms of the excitation energies
$E_\pm=\hbar\omega_\pm(0)$,
\begin{equation}
E_+E_-
=
\frac{\hbar^2\kappa}{I_\nu}
\sqrt{1-b^2},
\label{eq:collective_energy_product}
\end{equation}
and
\begin{equation}
E_+^2+E_-^2
=
\hbar^2
\left(
\frac{2\kappa}{I_\nu}
+\frac{B_\nu^2}{I_\nu^2}
\right).
\label{eq:collective_energy_sum}
\end{equation}

At fixed stiffness and inertia, the Berry curvature
increases the upper excitation energy and decreases
the lower one while preserving their product.

For $B_\nu\to0$, the collective gap reduces to
Eq.~(\ref{eq:collective_static_gap}).
In the opposite regime,
\begin{equation}
B_\nu^2\gg\kappa I_\nu,
\end{equation}
the frequencies behave as
\begin{equation}
\begin{split}
\omega_+(0)&\simeq\frac{|B_\nu|}{I_\nu},\\
\omega_-(0)&\simeq
\frac{\kappa\sqrt{1-b^2}}{|B_\nu|}.
\end{split}
\end{equation}
The geometric contribution thus produces two
parametrically separated energy scales.

The collective gap closes at the boundary of
stability, $|b|=1$.
In the absence of Berry curvature,
\begin{equation}
\Delta_\nu\sim(1-|b|)^{1/2}.
\end{equation}
For fixed finite $B_\nu$, expansion of
Eq.~(\ref{eq:berry_collective_gap}) gives
\begin{equation}
\Delta_\nu
\simeq
\hbar\kappa
\sqrt{
\frac{1-b^2}{2\kappa I_\nu+B_\nu^2}
}.
\end{equation}
The Berry curvature modifies the coefficient
governing the closing of the gap but preserves
the Gaussian critical exponent $1/2$.

At $|b|=1$, the Hessian develops a zero eigenvalue,
while for $|b|>1$ the equilibrium configuration
becomes unstable.
Higher-order contributions are required to determine
whether this instability corresponds to a genuine
phase transition.

The collective gap originates from the stiffness
and finite inertia of the reconstructed vacuum.
The Berry curvature redistributes the excitation
energies rather than generating the gap itself.
Its persistence in the infrared limit requires
control of the scale dependence of the collective
coefficients, while its extension to the complete
physical spectrum of QCD requires control of the
remaining physical degrees of freedom.

\subsection{Spectral constraints on the projected
Berry curvature}
\label{subsec:berry_spectral_bound}

The preceding spectral relations allow us to
constrain the projected Berry curvature without
specifying the microscopic structure of the retained
adiabatic sector.

Combining Eqs.~(\ref{eq:collective_energy_product})
and (\ref{eq:collective_energy_sum}), we obtain
\begin{equation}
(E_+-E_-)^2
=
\frac{\hbar^2B_\nu^2}{I_\nu^2}+
\frac{2\hbar^2\kappa}{I_\nu}
\left(1-\sqrt{1-b^2}\right).
\end{equation}

Introducing the geometric infrared energy scale
\begin{equation}
\Lambda_B^{(\nu)}
=
\frac{\hbar|B_\nu|}{I_\nu},
\end{equation}
the stability condition implies
\begin{equation}
\Lambda_B^{(\nu)}
\leq E_+-E_-.
\end{equation}
For $b=0$, the separation is entirely geometric,
\begin{equation}
E_+-E_-=\Lambda_B^{(\nu)}.
\end{equation}

For nonvanishing $b$, static mixing contributes
positively to the squared spectral separation.
The excitation energies therefore constrain the
geometric scale without determining it uniquely.

This result extends to arbitrary positive-definite
inertia and stiffness matrices.
At zero momentum, the secular equation reads
\begin{equation}
\det
\left[
K-\omega^2I^{(\nu)}
+i\omega C^{(\nu)}
\right]=0,
\end{equation}
where
\begin{equation}
C^{(\nu)}
=
B_\nu
\begin{pmatrix}
0&1\\
-1&0
\end{pmatrix}.
\end{equation}

We introduce the inertia-normalized matrices
\begin{equation}
\widetilde K
=
\left(I^{(\nu)}\right)^{-1/2}
K
\left(I^{(\nu)}\right)^{-1/2},
\end{equation}
and
\begin{equation}
\widetilde C^{(\nu)}
=
\left(I^{(\nu)}\right)^{-1/2}
C^{(\nu)}
\left(I^{(\nu)}\right)^{-1/2}.
\end{equation}
The secular equation becomes
\begin{equation}
\det
\left[
\widetilde K-\omega^2\mathbf 1
+i\omega\widetilde C^{(\nu)}
\right]=0.
\end{equation}

In two dimensions, the normalized antisymmetric
matrix takes the form
\begin{equation}
\widetilde C^{(\nu)}
=
\mathcal B_\nu
\begin{pmatrix}
0&1\\
-1&0
\end{pmatrix},
\end{equation}
where
\begin{equation}
\mathcal B_\nu
=
\frac{B_\nu}{\sqrt{\det I^{(\nu)}}}.
\end{equation}

Let $\lambda_1$ and $\lambda_2$ denote the positive
eigenvalues of $\widetilde K$.
An orthogonal transformation diagonalizes
$\widetilde K$ while preserving the magnitude
of $\mathcal B_\nu$.
The secular equation reduces to
\begin{equation}
(\lambda_1-\omega^2)
(\lambda_2-\omega^2)
-\omega^2\mathcal B_\nu^2=0,
\end{equation}
or
\begin{equation}
\omega^4
-
(\lambda_1+\lambda_2+\mathcal B_\nu^2)
\omega^2
+\lambda_1\lambda_2=0.
\end{equation}

The corresponding spectral relations are
\begin{equation}
\omega_+^2+\omega_-^2
=
\lambda_1+\lambda_2+\mathcal B_\nu^2,
\end{equation}
and
\begin{equation}
\omega_+^2\omega_-^2
=
\lambda_1\lambda_2.
\end{equation}

The preservation of the frequency product is
therefore a general property of quadratic two-mode
dynamics with an antisymmetric velocity-dependent
coupling.

In terms of the excitation energies,
\begin{equation}
(E_+-E_-)^2
=
\hbar^2\mathcal B_\nu^2+\hbar^2
\left(
\sqrt{\lambda_1}-\sqrt{\lambda_2}
\right)^2.
\label{eq:general_berry_splitting}
\end{equation}

The geometric infrared energy scale is consequently
defined by
\begin{equation}
\Lambda_B^{(\nu)}
=
\frac{\hbar|B_\nu|}
{\sqrt{\det I^{(\nu)}}}.
\label{eq:geometric_IR_scale}
\end{equation}
Since the second term in
Eq.~(\ref{eq:general_berry_splitting}) is nonnegative,
we obtain the general spectral inequality
\begin{equation}
\Lambda_B^{(\nu)}
\leq E_+-E_-.
\label{eq:general_berry_spectral_bound}
\end{equation}

Equality holds when $\lambda_1=\lambda_2$.
The inequality is independent of the choice of
collective coordinates and remains valid for
arbitrary positive-definite inertia and stiffness
matrices within the quadratic two-mode approximation.

Using the pullback of the microscopic Berry
curvature, the geometric scale can be expressed as
\begin{equation}
\Lambda_B^{(\nu)}
=
\frac{\hbar}{\sqrt{\det I^{(\nu)}}}
\left|
\left.
\mathcal F_{IJ}^{(\nu)}
\frac{\partial A^I}{\partial P_+}
\frac{\partial A^J}{\partial P_-}
\right|_{P=P^{(0)}}
\right|.
\end{equation}

At finite momentum, the same construction applies
under the replacement
\begin{equation}
K\longrightarrow K+|k|^2G,
\end{equation}
provided that the resulting stiffness matrix
remains positive definite.

Within the local quadratic approximation, with
momentum-independent inertia and Berry matrices,
we therefore obtain
\begin{equation}
\Lambda_B^{(\nu)}
\leq E_+(k)-E_-(k).
\label{eq:finite_momentum_berry_bound}
\end{equation}

In particular, the zero-momentum inequality is
independent of the collective gradient matrix $G$.

These results establish a quantitative connection
between the Berry geometry and the collective
excitation spectrum.
A nonvanishing spectral separation does not imply
a nonvanishing Berry curvature, but constrains
its inertia-normalized magnitude.

In Sec.~\ref{sec:lattice_berry}, we investigate
this constraint through Bayesian analyses of
scalar excitation energies obtained from lattice
QCD with dynamical fermions.

\section{Positive Berry-covariant infrared Hamiltonian}
\label{sec:positive_hamiltonian}
After imposing the gauge constraints, let $q^A$ denote physical collective coordinates in a preserved sector $\nu$. The covariant derivatives satisfy
\begin{equation}
 D_A^{(\nu)}=\partial_A-i\mathcal A_A^{(\nu)},\qquad [D_A^{(\nu)},D_B^{(\nu)}]=-i\mathcal F_{AB}^{(\nu)}.
\end{equation}
\subsection{Positive factorization and dressed vacuum}
We construct $H_{\rm IR}^{(\nu)}=Q_\nu^\dagger Q_\nu$, so that $\langle H_{\rm IR}^{(\nu)}\rangle=\|Q_\nu\Psi\|^2\geq0$. A normalizable solution of $Q_\nu\Psi_{0,\nu}=0$ with compatible boundary conditions defines the zero-energy reference vacuum. This factorization does not assume supersymmetry of QCD \cite{CooperKhareSukhatme}.
Locally, $\Psi_\nu=U_\nu(C)\psi_\nu$, where $U_\nu(C)=\mathcal P\exp(i\int_C\mathcal A_A^{(\nu)}dq^A)$. The transport is generally path dependent. In a local radial frame the radial connection can be set to zero, without removing the global geometry. For constant radial inertia $I_\nu>0$ and real superpotential $W_\nu$, define
\begin{equation}
 Q_\nu=\frac{\hbar}{\sqrt{2I_\nu}}(D_r^{(\nu)}+W_\nu),\qquad Q_\nu^\dagger=\frac{\hbar}{\sqrt{2I_\nu}}(-D_r^{(\nu)}+W_\nu).
\end{equation}
The radial measure is absorbed into the reduced wave function. The ground state and Riccati potential are
\begin{equation}
 u_{0,\nu}=N_\nu\exp[-\int^r W_\nu(s)ds],\qquad W_\nu=-\frac{d}{dr}\ln u_{0,\nu},
\end{equation}
\begin{equation}
 V_\nu=\frac{\hbar^2}{2I_\nu}(W_\nu^2-W_\nu').
\end{equation}
\subsection{Partner Hamiltonians and gap bound}
The partner operators are
\begin{equation}
 H_\nu^{(\mp)}=\frac{\hbar^2}{2I_\nu}\left(-\frac{d^2}{dr^2}+W_\nu^2\mp W_\nu'\right),
\end{equation}
where $H^{(-)}=Q^\dagger Q$ and $H^{(+)}=QQ^\dagger$. Their difference is $\hbar^2 W_\nu'/I_\nu$. The intertwining relations $QH^{(-)}=H^{(+)}Q$ and $Q^\dagger H^{(+)}=H^{(-)}Q^\dagger$ imply identical strictly positive spectra for compatible self-adjoint domains: a normalized eigenstate of energy $E>0$ maps to $Qu/\sqrt E$. If $W_\nu'\geq c_\nu>0$, then $H^{(+)}\geq\hbar^2c_\nu/I_\nu$, yielding
\begin{equation}
 \Delta_\nu^{\rm rad}\geq\hbar^2c_\nu/I_\nu.
\end{equation}
Equivalently, the normalized density $\rho_{0,\nu}=|u_{0,\nu}|^2$ satisfies $-(\ln\rho_{0,\nu})''\geq2c_\nu$.
\subsection{Riccati reconstruction and discrete spectrum}
Consider the normalizable profile
\begin{equation}
 u_{0J}=N_J r^{J+1}e^{-ar^2+br},\qquad a>0,\quad J\geq0,
\end{equation}
where $N_J^{-2}=\int_0^\infty dr\,r^{2J+2}e^{-2ar^2+2br}$. Here $b$ has inverse-length dimension and is unrelated to the static mixing parameter. We obtain
\begin{equation}
 W_J=2ar-b-\frac{J+1}{r},\qquad W_J'=2a+\frac{J+1}{r^2}\geq2a,
\end{equation}
\begin{equation}
 \Delta_J^{\rm rad}\geq\frac{2a\hbar^2}{I_\nu}.
\end{equation}
The reconstructed potential is
\begin{equation}
 V_J(r)=\frac{\hbar^2}{2I_\nu}\bigg[4a^2r^2-4abr+\frac{2b(J+1)}r+\frac{J(J+1)}{r^2}+b^2-2a(2J+3)\bigg].
\end{equation}
Its quadratic growth at infinity and regular radial boundary conditions imply compact resolvent and a discrete spectrum. Define $x=\sqrt{2a}r$, $\xi=b/\sqrt{2a}$ and $H_J=(a\hbar^2/I_\nu)h_J$, with
\begin{equation}
 h_J=-\frac{d^2}{dx^2}+\mathcal V_J(x;\xi),
\end{equation}
\begin{equation}
 \mathcal V_J=x^2-2\xi x+\frac{2\xi(J+1)}x+\frac{J(J+1)}{x^2}+\xi^2-2J-3.
\end{equation}
The dimensionless superpotential is $\mathcal W_J=x-\xi-(J+1)/x$, with $\mathcal W_J'\geq1$. Thus
\begin{equation}
 E_{nJ}=\frac{a\hbar^2}{I_\nu}\varepsilon_{nJ},\qquad \varepsilon_{nJ}\geq2\quad(\varepsilon_{nJ}>0).
\end{equation}
\subsection{Physical interpretation}
The radial gap follows from localization of the dressed vacuum, whereas the collective gap of Sec.~V follows from stiffness and inertia. Equating them requires dynamical matching. The radial bound is uniform in $J$ for common $a,I_\nu$ and persists in the infrared if $a/I_\nu$ remains bounded away from zero. Separate zero-energy normalizations do not determine relative sector energies.

\section{Collective infrared QCD spectrum: comparison with pure Yang--Mills lattice results}
\label{sec:radial_spectrum}
We investigate the spectrum of the radial Hamiltonian of Sec.~VI. Pure Yang--Mills results provide a benchmark, not a quantitative constraint on full QCD, whose fast fermionic degrees of freedom contribute to the Berry geometry.
\subsection{Numerical spectrum and convergence}
For $\xi=0$, the regular radial oscillator has eigenfunctions proportional to $x^{J+1}e^{-x^2/2}L_n^{J+1/2}(x^2)$ and eigenvalues $\varepsilon_{nJ}(0)=4n$. For general $\xi$, we discretize the radial equation on $x_i=i\delta x$, $\delta x=L/(N+1)$, with Dirichlet conditions at $0,L$:
\begin{equation}
 (h_J)_{ij}=\left[\frac{2}{(\delta x)^2}+\mathcal V_J(x_i;\xi)\right]\delta_{ij}-\frac{\delta_{i,j+1}+\delta_{i,j-1}}{(\delta x)^2}.
\end{equation}
The excitation energies are $\varepsilon_{nJ}^{(N)}=\lambda_{nJ}^{(N)}-\lambda_{0J}^{(N)}$. With $L=16$, comparison of $N=16000$ and $32000$ for $J=0,\ldots,5$, $n=1,2$, gives maximum differences $1.9\times10^{-6}$ at $\xi=0.63$ and $1.0\times10^{-5}$ at the negative lattice-calibrated value. The Gaussian spectrum is reproduced within discretization accuracy.
\subsection{Scalar excitation ratio and lattice calibration}
Define $R(\xi)=\varepsilon_{20}/\varepsilon_{10}$, with $R(0)=2$. The pure $SU(3)$ benchmark \cite{AthenodorouTeper} is $M_{0^{++}}=1.651(23)$ GeV, $M_{0^{++*}}=2.840(40)$ GeV and $R_{\rm lat}=1.720(16)$, differing from the Gaussian ratio by $16.28\%$ relative to the lattice value.
\begin{figure}[t]
\centering\includegraphics[width=.85\linewidth]{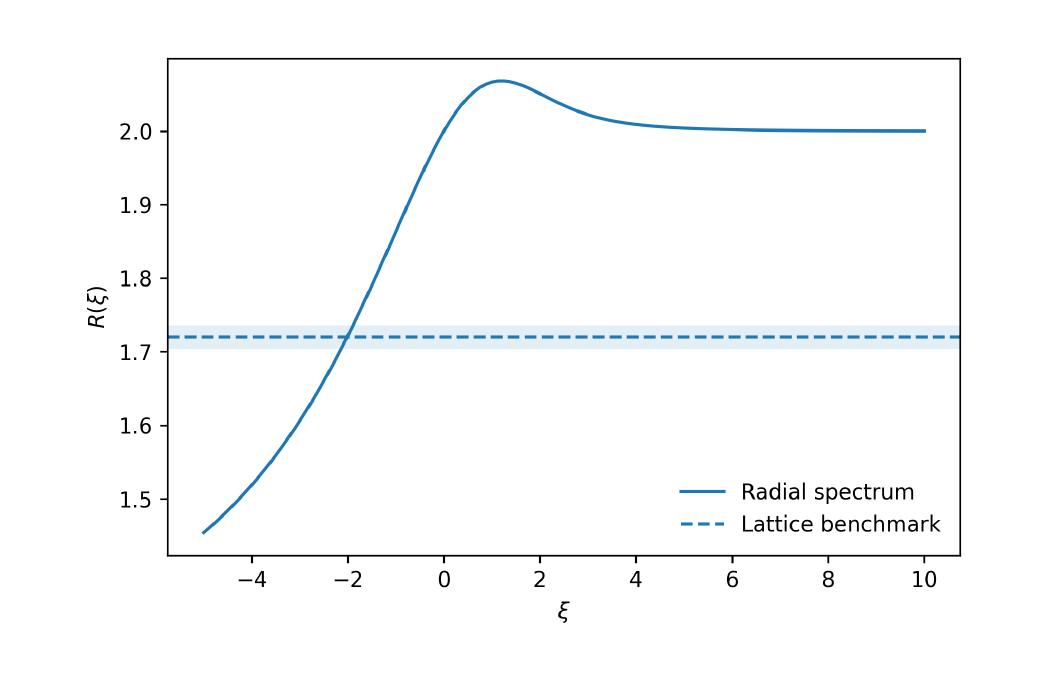}
\caption{Scalar excitation ratio $R(\xi)$ and pure Yang--Mills lattice benchmark.}
\end{figure}
For large positive $\xi$, the positive zero of $\mathcal W_J$ is
\begin{equation}
 x_0=\frac{\xi+\sqrt{\xi^2+4(J+1)}}2\simeq\xi+\frac{J+1}{\xi}.
\end{equation}
Since $\mathcal W_J'(x_0)\to1$, the low-lying spectrum approaches $\varepsilon_{nJ}\to2n$ and $R\to2$. Negative $\xi$ is equally compatible with normalizability and the gap bound.
\begin{table}[t]\centering
\caption{Dimensionless scalar excitation energies and ratios.}
\begin{tabular}{rrrr}\hline\hline
$\xi$&$\varepsilon_{10}$&$\varepsilon_{20}$&$R$\\\hline
-3.00&13.48783&21.65930&1.60584\\
-2.00&9.11801&15.69682&1.72152\\
-1.00&6.00000&11.17949&1.86325\\
0.00&4.00000&8.00000&2.00000\\
0.63&3.22135&6.61563&2.05368\\
1.00&2.90299&6.00000&2.06683\\
2.00&2.40598&4.93512&2.05119\\
5.00&2.07819&4.16502&2.00416\\
10.00&2.01990&4.04038&2.00029\\\hline\hline
\end{tabular}\end{table}
Solving $R(\xi_{\rm lat})=R_{\rm lat}$ gives $\xi_{\rm lat}\simeq-2.012$, $\varepsilon_{10}=9.16147$, $\varepsilon_{20}=15.75772$. Matching the first scalar mass gives $a\hbar^2/I_\nu\simeq0.18021$ GeV and $E_{20}\simeq2.83972$ GeV. These are calibrations, not independent predictions.
\subsection{Angular-sector dependence}
The Hellmann--Feynman relations are
\begin{equation}
 \partial_\xi\varepsilon_{nJ}=2\xi+2(J+1)\langle x^{-1}\rangle_{nJ}-2\langle x\rangle_{nJ},
\end{equation}
\begin{equation}
 \partial_J\varepsilon_{nJ}=2\xi\langle x^{-1}\rangle_{nJ}+(2J+1)\langle x^{-2}\rangle_{nJ}-2.
\end{equation}
The second relation uses a continuous extension of $J$ and differentiable eigenstates. Since $\varepsilon_{0J}=0$, subtracting the vacuum relation yields
\begin{equation}
 \partial_J\varepsilon_{nJ}={}2\xi(\langle x^{-1}\rangle_{nJ}-\langle x^{-1}\rangle_{0J})+(2J+1)(\langle x^{-2}\rangle_{nJ}-\langle x^{-2}\rangle_{0J}).
\end{equation}
Define $\rho_{nJ}=\varepsilon_{nJ}/\varepsilon_{10}$. The Gaussian result $\rho_{nJ}(0)=n$ is independent of $J$. The numerical values below increase with $J$ for positive $\xi$ and decrease for $\xi_{\rm lat}$.
\begin{table}[t]\centering
\caption{Normalized collective excitation energies.}
\begin{tabular}{rrrrr}\hline\hline
$J$&$\rho_{1J}(0.63)$&$\rho_{2J}(0.63)$&$\rho_{1J}(\xi_{\rm lat})$&$\rho_{2J}(\xi_{\rm lat})$\\\hline
0&1.00000&2.05368&1.00000&1.72000\\
1&1.04269&2.11754&0.86419&1.57159\\
2&1.06777&2.15785&0.78752&1.47480\\
3&1.08491&2.18657&0.73794&1.40606\\
4&1.09763&2.20847&0.70300&1.35444\\
5&1.10757&2.22595&0.67691&1.31407\\\hline\hline
\end{tabular}\end{table}
\subsection{Regge-like behavior and interpretation}
A linear fit $J\simeq\alpha_0+\alpha'\rho_{1J}^2$ over $J=0,\ldots,5$ yields $(\alpha_0,\alpha')=(-21.9615,21.4704)$ at $\xi=0.63$, with $R_{\rm fit}^2=0.9344$, and $(8.0718,-8.6519)$ at $\xi_{\rm lat}$.
\begin{figure}[t]\centering
\includegraphics[width=.85\linewidth]{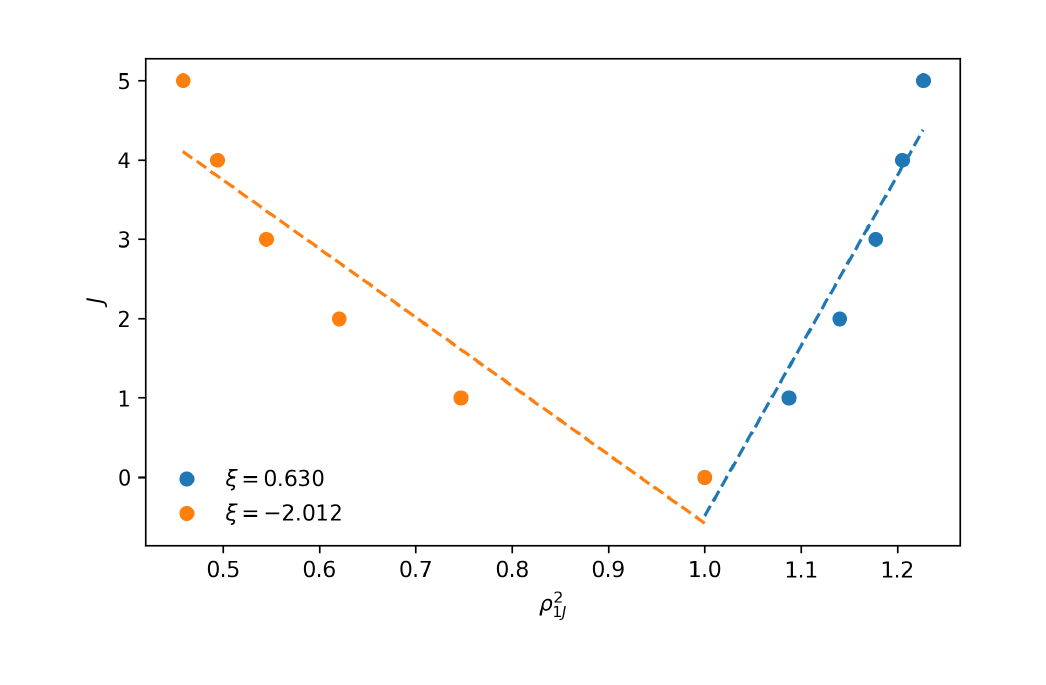}
\caption{Angular-sector label versus squared normalized first excitation energy for the two deformation parameters.}
\end{figure}
The positive slope is reminiscent of lattice Regge trajectories \cite{MeyerTeper}; the negative slope shows that matching scalar masses does not ensure agreement in other sectors. A common Hamiltonian would determine $E_{nJ}=E_{0J}+(a\hbar^2/I_\nu)\varepsilon_{nJ}$, including relative sector energies $E_{0J}$ and physical spin assignments. The present results concern radial excitations, not complete physical Regge trajectories. Comparing $H_{\rm IR}^{\rm QCD}$ and $H_{\rm IR}^{\rm YM}$ within a common geometric framework would be necessary to isolate fermionic contributions.

\section{Infrared scaling and lattice torelon energies}
\label{sec:torelon}

The infrared scaling relations derived in Sec.~II
provide a criterion for the energetic inaccessibility
of extended dressed configurations.
We now investigate their phenomenological implications
using lattice torelon energies.
Our purpose is to constrain the effective infrared
scaling exponent and its associated energy scale,
and to examine their compatibility with linear
confinement.

\subsection{Geometric confinement and extended configurations}

Equations~(\ref{eq:infrared_RG_dispersion}) and (\ref{eq:extended_cloud_energy}) imply that extended dressed configurations satisfy the geometric confinement criterion $\gamma_\pm>1$.

The particular realization $\gamma_\pm=2$ gives
\begin{equation}
E_{\mathrm{cloud}}^{(\pm)}(L)
\sim\hbar\mu^2L.
\end{equation}
In natural units, the coefficient of this linear
dependence has mass dimension two and can be
associated, through an appropriate matching, with
an effective string tension.

Linear confinement is thus a particular realization
of the more general infrared scaling behavior.
Whether this realization is selected dynamically
can be investigated through comparison with lattice
observables.

\subsection{Phenomenological matching to lattice torelons}

In pure Yang--Mills theory, a torelon is created
by a spatial Wilson line winding around a periodic
direction.
For a sufficiently long flux tube, its ground-state
energy in four space-time dimensions is described
by the Nambu--Goto expression
\begin{equation}
E_{\mathrm{NG}}(L)
=
\sigma L
\left(
1-\frac{2\pi}{3\sigma L^2}
\right)^{1/2},
\end{equation}
where $\sigma$ is the string tension.
Its large-$L$ expansion,
\begin{equation}
E_{\mathrm{NG}}(L)
=
\sigma L-\frac{\pi}{3L}
+\mathcal O(L^{-3}),
\end{equation}
contains the universal L\"uscher correction associated
with the transverse fluctuations of the flux tube.

Motivated by the anomalous infrared dispersion,
we introduce the leading energy
\begin{equation}
E_{\mathrm{IR}}(L)
=
\Lambda_{\mathrm{IR}}^\gamma L^{\gamma-1},
\end{equation}
where $\Lambda_{\mathrm{IR}}$ is an effective
infrared matching scale and $\gamma$ is treated
as a free scaling exponent.

We incorporate the finite-length correction through
the phenomenological parametrization
\begin{equation}
E_{\mathrm{BO}}(L)
=
E_{\mathrm{IR}}(L)
\left[
1-\frac{2\pi}{3LE_{\mathrm{IR}}(L)}
\right]^{1/2}.
\label{eq:torelon_BO_energy}
\end{equation}
Equivalently,
\begin{equation}
E_{\mathrm{BO}}^2(L)
=
\Lambda_{\mathrm{IR}}^{2\gamma}L^{2\gamma-2}
-\frac{2\pi}{3}
\Lambda_{\mathrm{IR}}^\gamma L^{\gamma-2}.
\end{equation}

For $\gamma=2$, the Nambu--Goto expression is
recovered exactly, with
\begin{equation}
\sigma=\Lambda_{\mathrm{IR}}^2.
\end{equation}
For $\gamma>0$, the large-$L$ expansion gives
\begin{equation}
\begin{split}
E_{\mathrm{BO}}(L)
={}&
\Lambda_{\mathrm{IR}}^\gamma L^{\gamma-1}
-\frac{\pi}{3L}\\
&-\frac{\pi^2}
{18\Lambda_{\mathrm{IR}}^\gamma L^{\gamma+1}}
+\cdots.
\end{split}
\end{equation}

This parametrization preserves the leading anomalous
scaling while incorporating the conventional
finite-length correction.
Its extension to $\gamma\neq2$ is a phenomenological
assumption rather than a consequence of the Berry
geometry.
It provides a common framework for comparing linear
confinement with more general infrared scaling
without assuming that the dressed configurations
are fundamental strings.

\subsection{Bayesian determination of the infrared
scaling exponent}

We consider the lattice torelon energies reported
in Ref.~\cite{AthenodorouTorelon}, summarized in
Table~\ref{tab:torelon_data}.

\begin{table}[t]
\centering
\caption{Lattice torelon energies used in the Bayesian
analysis. The spatial extents and energies are
expressed in lattice units.}
\label{tab:torelon_data}
\begin{tabular}{ccc}
\hline\hline
$L/a$ & $aE_{\mathrm{lat}}$ & Statistical uncertainty\\
\hline
16 & 0.2167 & 0.0100\\
24 & 0.3655 & 0.0241\\
\hline\hline
\end{tabular}
\end{table}

Introducing the dimensionless variables
\begin{equation}
N=\frac{L}{a},
\qquad
\ell_{\mathrm{IR}}=a\Lambda_{\mathrm{IR}},
\end{equation}
the leading energy becomes
\begin{equation}
aE_{\mathrm{IR}}(N)
=
\ell_{\mathrm{IR}}^\gamma N^{\gamma-1}.
\end{equation}

To reduce the correlation between the normalization
and the scaling exponent, we define the amplitude
at the reference extent $N_0=20$,
\begin{equation}
A=\ell_{\mathrm{IR}}^\gamma N_0^{\gamma-1}.
\end{equation}
The leading dimensionless energy is then
\begin{equation}
q(N;A,\gamma)
=
A\left(\frac{N}{N_0}\right)^{\gamma-1}.
\end{equation}
Equation~(\ref{eq:torelon_BO_energy}) becomes
\begin{equation}
e_{\mathrm{th}}(N;A,\gamma)
=
\left[
q^2(N;A,\gamma)
-\frac{2\pi}{3N}q(N;A,\gamma)
\right]^{1/2}.
\label{eq:torelon_theoretical_energy}
\end{equation}

Denoting the lattice data by
\begin{equation}
\mathcal D=\{N_i,e_i,s_i\},
\end{equation}
where $e_i=aE_i$ and $s_i$ is the corresponding
statistical uncertainty, we adopt the Gaussian
likelihood
\begin{equation}
\begin{split}
\mathcal L(\mathcal D|A,\gamma)
={}&
\prod_{i=1}^{2}
\frac{1}{\sqrt{2\pi}s_i}\\
&\times
\exp\left[
-\frac{
(e_i-e_{\mathrm{th}}(N_i;A,\gamma))^2
}{2s_i^2}
\right].
\end{split}
\end{equation}

The statistical uncertainties are treated as
independent because their covariance matrix is
unavailable.
Parameter configurations for which the argument
of the square root in
Eq.~(\ref{eq:torelon_theoretical_energy})
is negative are assigned zero likelihood.

We adopt independent uniform priors,
\begin{equation}
\begin{split}
A&\sim\mathcal U(0.15,0.65),\\
\gamma&\sim\mathcal U(0.5,3.5).
\end{split}
\end{equation}
The prior for $\gamma$ includes both confining
and nonconfining realizations.

The joint posterior distribution is
\begin{equation}
p(A,\gamma|\mathcal D)
=
\frac{
\mathcal L(\mathcal D|A,\gamma)
\pi(A)\pi(\gamma)
}{Z_{\mathrm{BO}}},
\end{equation}
where the Bayesian evidence is
\begin{equation}
Z_{\mathrm{BO}}
=
\int dA\,d\gamma\,
\mathcal L(\mathcal D|A,\gamma)
\pi(A)\pi(\gamma).
\end{equation}

The marginalized posterior for the scaling exponent
is obtained from
\begin{equation}
p(\gamma|\mathcal D)
=
\int dA\,p(A,\gamma|\mathcal D),
\end{equation}
while the infrared matching scale is reconstructed
through
\begin{equation}
a\Lambda_{\mathrm{IR}}
=
\left(
\frac{A}{N_0^{\gamma-1}}
\right)^{1/\gamma}.
\end{equation}

The posterior distributions and Bayesian evidence
are evaluated by direct numerical integration over
a two-dimensional parameter grid.

\subsection{Numerical results and physical interpretation}

\begin{figure}[t]
\centering
\includegraphics[width=0.85\linewidth]{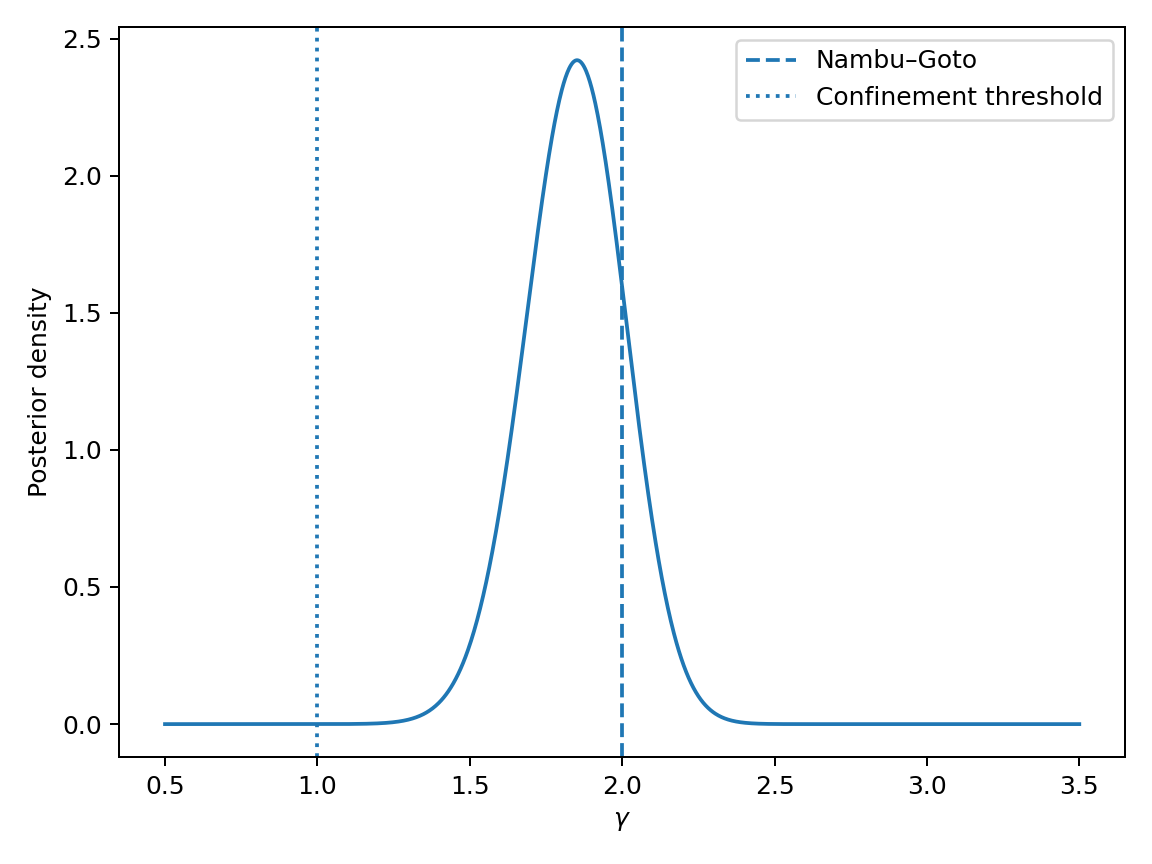}
\caption{Marginalized posterior probability density
of the effective infrared scaling exponent $\gamma$.
The vertical lines indicate the geometric confinement
threshold, $\gamma=1$, and the linear confining
realization, $\gamma=2$.}
\label{fig:torelon_gamma}
\end{figure}

The marginalized posterior distribution of the
infrared scaling exponent is displayed in
Fig.~\ref{fig:torelon_gamma}.

The numerical analysis yields
\begin{equation}
\gamma=1.845^{+0.314}_{-0.335},
\end{equation}
with a 95\% credible interval
\begin{equation}
1.510\leq\gamma\leq2.159.
\end{equation}

The entire credible interval satisfies the geometric
confinement criterion $\gamma>1$ and includes the
linear confining realization $\gamma=2$.

The corresponding infrared matching scale is
\begin{equation}
a\Lambda_{\mathrm{IR}}\simeq0.144.
\end{equation}
Using the approximate lattice scale adopted in the
numerical analysis, we obtain
\begin{equation}
\Lambda_{\mathrm{IR}}\simeq228\,\mathrm{MeV}.
\end{equation}
This quantity characterizes the normalization of
the energy of extended dressed configurations
and should not be identified directly with the
conventional QCD scale $\Lambda_{\mathrm{QCD}}$.

To investigate whether the data favor a departure
from linear confinement, we compare the models
\begin{equation}
\begin{split}
\mathcal M_{\mathrm{NG}} &: \quad \gamma=2,\\
\mathcal M_{\mathrm{BO}} &: \quad \gamma\ \text{free}.
\end{split}
\end{equation}

The evidence for the fixed-exponent model is
\begin{equation}
Z_{\mathrm{NG}}
=
\int dA\,
\mathcal L(\mathcal D|A,\gamma=2)\pi(A).
\end{equation}
Defining the Bayes factor as
\begin{equation}
K_{\mathrm{BO,NG}}
=
\frac{Z_{\mathrm{BO}}}{Z_{\mathrm{NG}}},
\end{equation}
we obtain
\begin{equation}
\ln K_{\mathrm{BO,NG}}=-1.565.
\end{equation}

The principal numerical results are summarized in
Table~\ref{tab:torelon_results}.

\begin{table}[t]
\centering
\caption{Bayesian results for the infrared scaling
exponent and matching scale. The conversion to
physical units is approximate.}
\label{tab:torelon_results}
\begin{tabular}{lc}
\hline\hline
Quantity & Result\\
\hline
$\gamma$ & $1.845$\\
95\% credible interval & $[1.510,2.159]$\\
$a\Lambda_{\mathrm{IR}}$ & $0.144$\\
$\Lambda_{\mathrm{IR}}$ & $\simeq228\,\mathrm{MeV}$\\
$\ln K_{\mathrm{BO,NG}}$ & $-1.565$\\
\hline\hline
\end{tabular}
\end{table}

For the adopted prior measures, the Bayesian evidence
favors the fixed-exponent model.
The additional freedom associated with a variable
scaling exponent is therefore not required by the
available lattice data.

This result is compatible with the geometric
infrared construction, since linear confinement
is contained within its more general scaling
behavior.
However, the agreement does not distinguish the
geometric mechanism from the conventional effective
string description.

The analysis is exploratory, involving only two
lattice energies without their statistical
correlations, finite-spacing systematic uncertainties,
or independent variations of the finite-length
correction.

Furthermore, the torelon energies correspond to
pure Yang--Mills theory.
Identifying the inferred exponent with either
eigenvalue $\gamma_\pm$ of the QCD dressing matrix
requires an explicit matching between the
corresponding gauge-invariant observables.

Finally, the infrared matching scale
$\Lambda_{\mathrm{IR}}$ and the geometric energy
scale $\Lambda_B$ introduced in Sec.~V characterize
different aspects of the collective dynamics.
The former controls the energy of extended
configurations, whereas the latter determines the
geometric contribution to the separation between
collective excitation energies.

In the following section, we constrain $\Lambda_B$
using lattice QCD results with dynamical fermions.

\section{Berry Curvature and Bayesian Constraints
from Dynamical Lattice QCD}
\label{sec:lattice_berry}

The preceding sections have investigated two complementary
aspects of the infrared effective theory: the spectrum
associated with localized dressed configurations and the
scaling behavior of extended configurations.

We now address a different question, namely, whether
nonperturbative lattice observables can be used to constrain
the Berry curvature entering the collective dynamics.

The spectral relations established in Sec.~V provide
a particularly useful starting point. The projected
Berry curvature redistributes the collective excitation
energies while preserving their product at fixed
stiffness and inertia. Moreover, the spectral inequality
derived in Eq.~(\ref{eq:general_berry_spectral_bound})
establishes a direct connection between the magnitude
of the projected curvature and the separation between
the collective excitation energies.

To investigate the phenomenological implications of
these results, we consider lattice QCD with dynamical
fermions. This is particularly relevant to the present
construction, since the geometric dressing retains
the response of both quark and gluon degrees of freedom.

Our analysis proceeds in three steps. First, we use
the zero-momentum scalar spectrum to constrain the
geometric energy scale. Second, we incorporate the
finite-momentum excitation energies and examine the
corresponding Euclidean mixed correlators. Finally,
we investigate the sensitivity of the inferred
constraints to the parametrization of the collective
gradient matrix and to different Bayesian prior
measures.

\subsection{Matching to scalar lattice QCD observables}

We consider the recent lattice investigation of
scalar glueball--$s\bar{s}$ mixing in one-flavor
QCD by Gui et al.~\cite{GuiScalarMixing}.

The calculation was performed on an anisotropic
$16^3\times128$ lattice, with spatial lattice spacing
$a_s\simeq0.148~{\rm fm}$ and inverse temporal
lattice spacing
\begin{equation}
a_t^{-1}=6.66(5)~{\rm GeV}.
\end{equation}

The anisotropy is approximately
\begin{equation}
\xi=\frac{a_s}{a_t}\simeq5.
\end{equation}

By solving a generalized eigenvalue problem involving
optimized gluonic and fermionic scalar operators,
the authors obtain the two lowest-lying masses
in the $J^{PC}=0^{++}$ channel,
\begin{equation}
\begin{split}
m_1 &= 1.296(20)~{\rm GeV},\\
m_2 &= 1.768(48)~{\rm GeV}.
\end{split}
\label{eq:lattice_scalar_masses}
\end{equation}

The corresponding mixing angle is
\begin{equation}
|\theta_{\rm lat}|=40.5(2.2)^\circ.
\label{eq:lattice_scalar_angle}
\end{equation}

Within a conventional phenomenological two-state
mixing model, the same lattice investigation
also reports a mixing energy
\begin{equation}
|x_s|=231(14)~{\rm MeV}.
\label{eq:lattice_scalar_mixing_energy}
\end{equation}

These results provide nonperturbative information
about the interplay between gluonic and fermionic
degrees of freedom in the scalar sector.

The connection with the present effective theory,
however, requires a matching prescription.

In particular, the collective coordinates $P_\pm$
introduced in Sec.~III are expectation values of
the same gauge-invariant gluonic operator in
different dressed sectors. They should therefore
not be identified directly with the gluonic and
fermionic interpolating operators employed in the
lattice calculation.

We instead assume that the two lowest scalar
excitations have nonvanishing overlap with the
collective fluctuations of the reconstructed
infrared vacuum.

Denoting the optimized lattice interpolating
operators by
\begin{equation}
\mathcal{O}
=
\begin{pmatrix}
\mathcal{O}_G\\
\mathcal{O}_s
\end{pmatrix},
\end{equation}
and the collective fluctuations by
\begin{equation}
\varphi
=
\begin{pmatrix}
\varphi_+\\
\varphi_-
\end{pmatrix},
\end{equation}
we introduce the low-energy matching
\begin{equation}
\mathcal{O}_i
=
W_{ia}\varphi_a+\cdots ,
\label{eq:lattice_operator_matching}
\end{equation}
where $W$ denotes a matrix of matching coefficients
and the omitted terms include higher-order
contributions and additional excitations.

The pole positions of the collective propagator
are preserved under an invertible linear matching,
whereas the spectral residues depend explicitly
on $W$.

This distinction is essential for the following
analysis. The excitation energies can be used
to constrain the parameters of the collective
Hamiltonian under the assumed spectral
identification. The interpretation of the
operator overlaps and mixing angles requires
additional information about the matching matrix.

We shall consequently distinguish between
spectroscopic constraints and constraints that
would require knowledge of the complete
correlation matrix.

\subsection{Collective propagator and dispersion relations}

We first consider the isotropic inertia
approximation developed in Sec.~V,
\begin{equation}
I^{(\nu)}_{ab}=I_\nu\delta_{ab}.
\end{equation}

In natural units, we introduce the characteristic
energy scales
\begin{equation}
\Lambda_0^2=\frac{\kappa}{I_\nu},
\qquad
\Lambda_B=\frac{|B_\nu|}{I_\nu}.
\label{eq:lattice_berry_scales}
\end{equation}

Here and below, the sector label $\nu$ is
suppressed for notational simplicity.

The scale $\Lambda_0$ characterizes the
stiffness of the reconstructed vacuum,
whereas $\Lambda_B$ characterizes the
inertia-normalized Berry curvature.

Choosing the orientation of the collective
coordinates such that the projected curvature
is nonnegative, the inverse propagator at
zero momentum becomes
\begin{equation}
D(\omega)
=
\begin{pmatrix}
\Lambda_0^2-\omega^2
&
b\Lambda_0^2+i\omega\Lambda_B
\\
b\Lambda_0^2-i\omega\Lambda_B
&
\Lambda_0^2-\omega^2
\end{pmatrix}.
\label{eq:lattice_inverse_propagator}
\end{equation}

The off-diagonal entries contain two physically
distinct contributions.

The first, proportional to $b$, originates
from the static coupling between the condensate
fluctuations. The second, proportional to
$\omega\Lambda_B$, originates from the
antisymmetric geometric term in the collective
action.

The latter contribution cannot in general
be absorbed into a frequency-independent
redefinition of the static mixing parameter.

The pole equation is
\begin{equation}
\det D(\omega)=0,
\end{equation}
which gives
\begin{equation}
\begin{split}
0={}&\omega^4
-(2\Lambda_0^2+\Lambda_B^2)\omega^2
\\
&+\Lambda_0^4(1-b^2).
\end{split}
\label{eq:lattice_characteristic_equation}
\end{equation}

The two positive excitation energies are
\begin{equation}
\begin{split}
E_\pm^2
={}&
\Lambda_0^2+\frac{\Lambda_B^2}{2}
\\
&\pm
\sqrt{
b^2\Lambda_0^4+
\Lambda_0^2\Lambda_B^2+
\frac{\Lambda_B^4}{4}
}.
\end{split}
\label{eq:lattice_berry_eigenvalues}
\end{equation}

Their product and sum satisfy
\begin{equation}
E_+E_-=\Lambda_0^2\sqrt{1-b^2},
\label{eq:lattice_berry_product}
\end{equation}
and
\begin{equation}
E_+^2+E_-^2=2\Lambda_0^2+\Lambda_B^2.
\label{eq:lattice_berry_sum}
\end{equation}

Consequently,
\begin{equation}
(E_+-E_-)^2
=\Lambda_B^2+2\Lambda_0^2
\left(1-\sqrt{1-b^2}\right).
\label{eq:lattice_berry_splitting}
\end{equation}

The two excitation energies therefore constrain
a combination of the static mixing and the
geometric curvature.

In particular, independently of the value
of the static mixing parameter,
\begin{equation}
\Lambda_B\leq E_+-E_-.
\label{eq:lattice_berry_upper_bound}
\end{equation}

Using the central values of the lattice masses
in Eq.~(\ref{eq:lattice_scalar_masses}), we obtain
\begin{equation}
\Lambda_B\leq472~{\rm MeV}.
\label{eq:lattice_central_bound}
\end{equation}

This is a constraint obtained from the central
spectral values rather than a statistical
credible limit.

The origin of the parameter degeneracy can
be understood analytically. For fixed values
of $E_+$ and $E_-$, the stiffness scale is
given by
\begin{equation}
\Lambda_0^2
=
\frac{E_+^2+E_-^2-\Lambda_B^2}{2},
\label{eq:lattice_degeneracy_scale}
\end{equation}
while the static mixing parameter satisfies
\begin{equation}
b^2
=
1-
\frac{
4E_+^2E_-^2
}{
(E_+^2+E_-^2-\Lambda_B^2)^2
}.
\label{eq:lattice_degeneracy_mixing}
\end{equation}

Thus, the two measured energies determine
a continuous family of collective Hamiltonians.

At one end of this family, the spectral
separation is entirely generated by static
mixing. At the other end, corresponding to
$b=0$, it is entirely generated by the
Berry curvature.

For the central lattice masses, the
zero-curvature realization gives
\begin{equation}
|b|\simeq0.301,
\end{equation}
whereas the purely geometric realization gives
\begin{equation}
\Lambda_B=0.472~{\rm GeV}.
\end{equation}

\begin{figure}[t]
\centering
\includegraphics[width=\columnwidth]{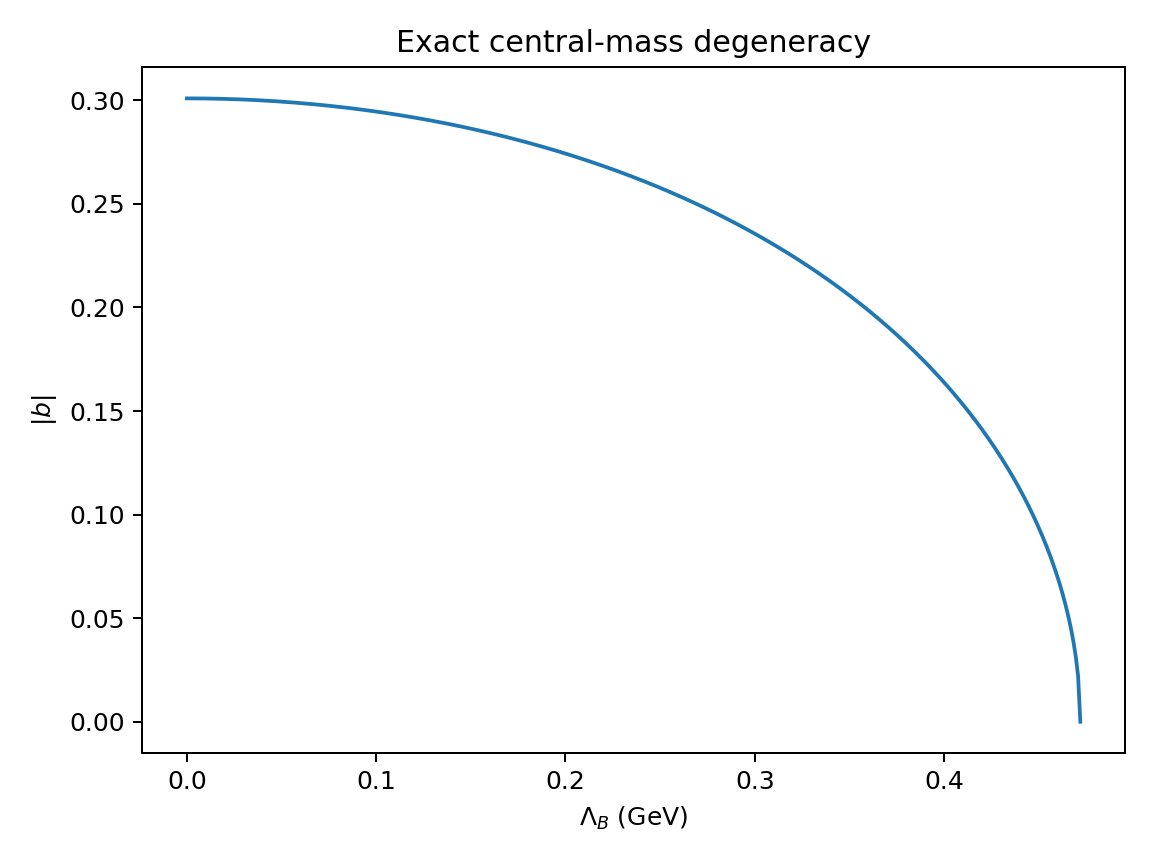}
\caption{Continuous degeneracy between the static
mixing parameter $|b|$ and the geometric energy
scale $\Lambda_B$, obtained by fixing the two
collective excitation energies to the central
values of the scalar lattice masses.}
\label{fig:lattice_berry_degeneracy}
\end{figure}

The continuous degeneracy between these
two limiting realizations is illustrated
in Fig.~\ref{fig:lattice_berry_degeneracy}.

The scalar spectrum alone therefore cannot
determine whether the Berry curvature is
nonvanishing. Nevertheless, it provides
a quantitative upper constraint on its
possible contribution to the collective
dynamics.

\subsection{Bayesian constraints from the scalar masses}

To incorporate the uncertainties of the
lattice masses, we perform a Bayesian
analysis of the collective excitation
energies.

We define the parameter vector
\begin{equation}
\boldsymbol{\vartheta}
=
(\Lambda_0,b,\Lambda_B).
\end{equation}

The likelihood is approximated by
\begin{equation}
\mathcal{L}_m
(\mathcal{D}_m|\boldsymbol{\vartheta})
\propto
\exp\left[
-\frac{1}{2}\chi_m^2
(\boldsymbol{\vartheta})
\right],
\label{eq:lattice_mass_likelihood}
\end{equation}
where
\begin{equation}
\chi_m^2
=
\frac{(E_--m_1)^2}{s_1^2}
+
\frac{(E_+-m_2)^2}{s_2^2},
\label{eq:lattice_mass_chi_squared}
\end{equation}
with
\begin{equation}
s_1=0.020~{\rm GeV},
\qquad
s_2=0.048~{\rm GeV}.
\end{equation}

Since the covariance matrix of the extracted
masses is not available in the data used here,
their uncertainties are treated as independent.

For this initial analysis, we adopt the priors
\begin{equation}
\begin{split}
\Lambda_0&\sim\mathcal{U}(0.5,2.5)~{\rm GeV},\\
b&\sim\mathcal{U}(0,1),\\
\Lambda_B&\sim\mathcal{U}(0,B_{\rm max}).
\end{split}
\label{eq:lattice_mass_priors}
\end{equation}

The restriction to nonnegative $b$ does not
reduce the range of zero-momentum spectra,
since the excitation energies depend on $b^2$.

The joint posterior distribution is
\begin{equation}
p(\boldsymbol{\vartheta}|\mathcal{D}_m)
=
\frac{
\mathcal{L}_m
(\mathcal{D}_m|\boldsymbol{\vartheta})
\pi(\boldsymbol{\vartheta})
}{
\mathcal{Z}
},
\end{equation}
where
\begin{equation}
\mathcal{Z}
=
\int d\boldsymbol{\vartheta}\,
\mathcal{L}_m
(\mathcal{D}_m|\boldsymbol{\vartheta})
\pi(\boldsymbol{\vartheta})
\end{equation}
is the Bayesian evidence.

The marginalized posterior distribution
of the Berry scale is obtained from
\begin{equation}
\begin{split}
p(\Lambda_B|\mathcal{D}_m)
={}&
\int d\Lambda_0\,db
\\
&\times
p(\Lambda_0,b,\Lambda_B|\mathcal{D}_m).
\end{split}
\label{eq:lattice_marginal_berry}
\end{equation}

We investigate the sensitivity of the
posterior distribution to the upper
boundary of the curvature prior by
considering
\begin{equation}
B_{\rm max}=0.6,\;1.0,\;2.0~{\rm GeV}.
\end{equation}

\begin{figure}[t]
\centering
\includegraphics[width=\columnwidth]
{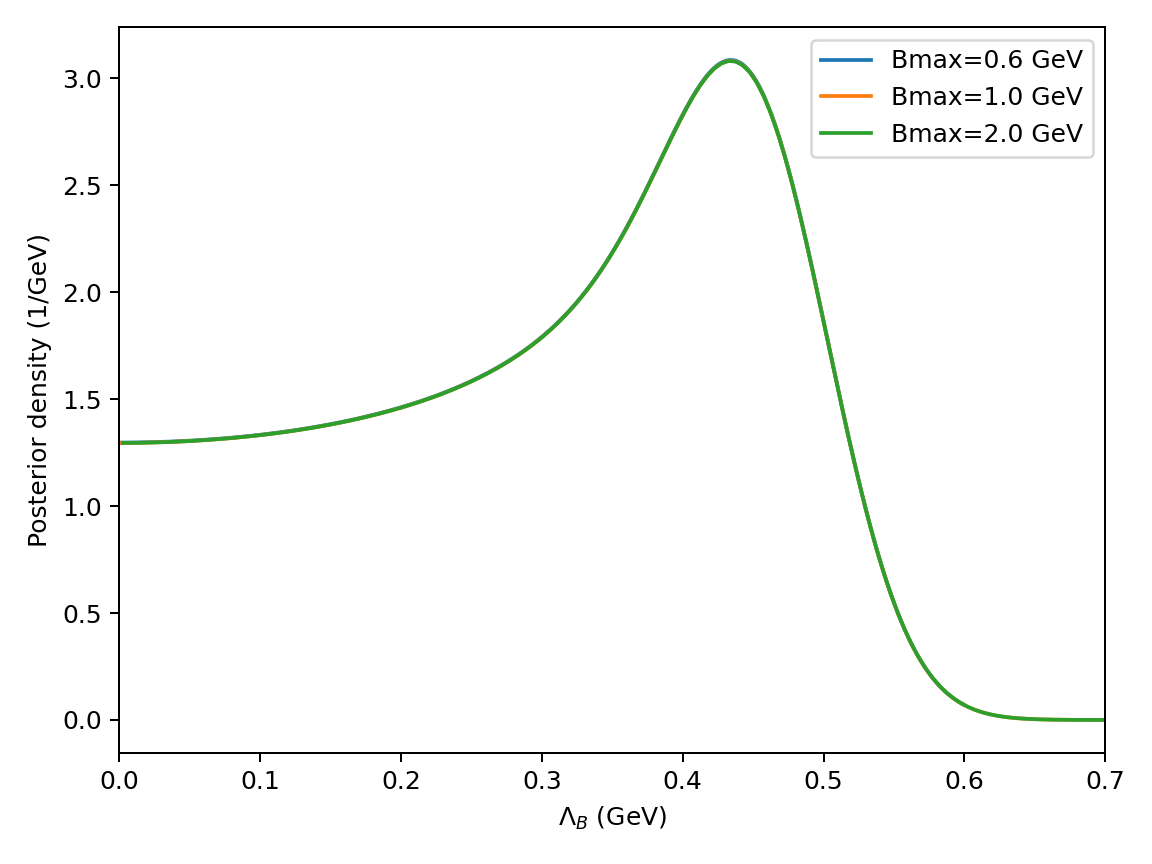}
\caption{Marginalized posterior distributions
of the geometric energy scale $\Lambda_B$
obtained from the two scalar lattice masses.
The different curves correspond to different
upper boundaries of the uniform prior on
$\Lambda_B$.}
\label{fig:lattice_mass_posterior}
\end{figure}

The resulting posterior distributions
are displayed in
Fig.~\ref{fig:lattice_mass_posterior}.

We compare the model containing both
static mixing and Berry curvature with
the corresponding zero-curvature model.

The Bayes factor is defined by
\begin{equation}
K=
\frac{
\mathcal{Z}_{b,B}
}{
\mathcal{Z}_{b,0}
}.
\end{equation}

The numerical results are summarized
in Table~\ref{tab:lattice_mass_bayes}.

\begin{table}[t]
\centering
\caption{Bayesian constraints obtained from
the two scalar lattice masses. The upper
limits correspond to one-sided $95\%$
posterior credible limits. All energy
scales are expressed in GeV.}
\label{tab:lattice_mass_bayes}
\begin{tabular}{cccc}
\hline\hline
$B_{\rm max}$ &
Median &
Upper limit &
$\ln K$\\
\hline
0.6 & 0.3361 & 0.5110 & 0.2507\\
1.0 & 0.3359 & 0.5113 & -0.2589\\
2.0 & 0.3346 & 0.5101 & -0.9520\\
\hline\hline
\end{tabular}
\end{table}

The inferred upper limit is remarkably
insensitive to the upper boundary of the
prior over the range considered.

The zero-momentum scalar spectrum gives
approximately
\begin{equation}
\Lambda_B\lesssim0.51~{\rm GeV}
\qquad (95\%~{\rm credibility}).
\label{eq:lattice_mass_berry_bound}
\end{equation}

The Bayesian evidence, however, does not
provide compelling support for introducing
a nonvanishing Berry curvature.

The nonzero posterior median should not
be interpreted as evidence for a detection.
It reflects the continuous parameter
degeneracy together with the adopted
prior measure.

The principal result of this initial
analysis is therefore an upper constraint
on the geometric energy scale.

\subsection{Finite-momentum spectrum and model comparison}

Additional information can be obtained
by examining the momentum dependence
of the collective excitation energies.

As an initial realization, we take
\begin{equation}
G_{ab}=I_\nu\delta_{ab},
\label{eq:lattice_isotropic_gradient}
\end{equation}
in natural units.

The corresponding inverse propagator is
\begin{equation}
D(\omega,\mathbf{k})
=
\begin{pmatrix}
d & u+i\omega\Lambda_B\\
u-i\omega\Lambda_B & d
\end{pmatrix},
\label{eq:lattice_finite_propagator}
\end{equation}
where
\begin{equation}
d=\Lambda_0^2+|\mathbf{k}|^2-\omega^2,
\qquad
u=b\Lambda_0^2.
\end{equation}

The pole equation gives
\begin{equation}
E_\pm^2(\mathbf{k})
=
\Lambda_0^2+|\mathbf{k}|^2
+\frac{\Lambda_B^2}{2}
\pm\frac{1}{2}
\left[
\Lambda_B^4
+4\Lambda_B^2(\Lambda_0^2+|\mathbf{k}|^2)
+4b^2\Lambda_0^4
\right]^{1/2}.
\label{eq:lattice_finite_dispersion}
\end{equation}
Defining the squared-energy separation
\begin{equation}
\mathcal{S}(\mathbf{k})
=
E_+^2(\mathbf{k})-E_-^2(\mathbf{k}),
\end{equation}
we obtain the relation
\begin{equation}
\mathcal{S}^2(\mathbf{k})
-
\mathcal{S}^2(\mathbf{0})
=
4\Lambda_B^2|\mathbf{k}|^2.
\label{eq:lattice_momentum_berry_relation}
\end{equation}

Within the isotropic gradient realization,
this relation provides a possible way of
distinguishing the geometric contribution
from static mixing.

In the absence of Berry curvature,
the squared-energy separation is independent
of momentum. A nonvanishing curvature
instead produces a momentum-dependent
separation.

The lattice calculation of
Ref.~\cite{GuiScalarMixing} provides
excitation energies at two spatial momenta,
corresponding to
\begin{equation}
\mathbf{n}=(0,0,0),
\qquad
\mathbf{n}=(0,0,1).
\end{equation}

The spatial momentum is estimated from
\begin{equation}
|\mathbf{k}|
=
\frac{2\pi|\mathbf{n}|}{16a_s}
=
\frac{2\pi|\mathbf{n}|}{16\xi a_t}.
\end{equation}

For the nonzero momentum considered here,
we obtain
\begin{equation}
|\mathbf{k}_1|\simeq0.523~{\rm GeV}.
\end{equation}

The lattice excitation energies used in
the analysis are listed in
Table~\ref{tab:lattice_finite_energies}.

\begin{table}[t]
\centering
\caption{Scalar lattice excitation energies
at zero and nonzero spatial momentum,
taken from Ref.~\cite{GuiScalarMixing}.
The energies are expressed in GeV.}
\label{tab:lattice_finite_energies}
\begin{tabular}{ccc}
\hline\hline
$\mathbf{n}$ & $E_-$ & $E_+$\\
\hline
$(0,0,0)$ & $1.303(25)$ & $1.781(79)$\\
$(0,0,1)$ & $1.388(30)$ & $1.829(63)$\\
\hline\hline
\end{tabular}
\end{table}

The central values do not exhibit the
positive change in $\mathcal{S}^2$
predicted by
Eq.~(\ref{eq:lattice_momentum_berry_relation}).

However, the uncertainties of the four
energies are sufficiently large that
the data remain compatible with a
vanishing change and with a range
of nonzero curvature values.

We therefore incorporate all four
energies into a Bayesian analysis.

The likelihood is defined by
\begin{equation}
\mathcal{L}_k
\propto
\exp\left(-\frac{1}{2}\chi_k^2\right),
\end{equation}
where
\begin{equation}
\chi_k^2
=
\sum_{j=0,1}
\sum_{\alpha=\pm}
\frac{
[E_\alpha(\mathbf{k}_j)
-E_{\alpha,j}^{\rm lat}]^2
}{
s_{\alpha,j}^2
}.
\label{eq:lattice_momentum_chi_squared}
\end{equation}

We again neglect the correlations between
the extracted lattice energies because
their covariance matrix is not available.

The combined masses employed in the
preceding subsection are not included
as additional independent observations,
since they were obtained from the same
underlying lattice analysis.

We consider three models,
\begin{equation}
\begin{split}
\mathcal{M}_0:&\quad
\Lambda_B=0,\quad b\ {\rm free},\\
\mathcal{M}_B:&\quad
b=0,\quad \Lambda_B\ {\rm free},\\
\mathcal{M}_{0B}:&\quad
b,\Lambda_B\ {\rm free}.
\end{split}
\label{eq:lattice_three_models}
\end{equation}

These models correspond, respectively,
to conventional static mixing, purely
geometric splitting, and the coexistence
of the two mechanisms.

For the stiffness scale and the static
mixing parameter, we adopt
\begin{equation}
\begin{split}
\Lambda_0&\sim\mathcal{U}(1,2)~{\rm GeV},\\
b&\sim\mathcal{U}(0,1).
\end{split}
\end{equation}

The prior on the Berry scale is taken
to be uniform over the interval
$[0,B_{\rm max}]$.

The posterior distributions and Bayesian
evidences are evaluated using scrambled
Sobol sequences with $2^{20}$ points
for each model and prior realization.

For $B_{\rm max}=1~{\rm GeV}$, the
results are summarized in
Table~\ref{tab:lattice_three_model_results}.

\begin{table}[t]
\centering
\caption{Bayesian comparison of the three
collective models using the four finite-
and zero-momentum lattice energies.
The upper limits correspond to one-sided
$95\%$ posterior credible limits.
The evidence is measured relative to
$\mathcal{M}_0$.}
\label{tab:lattice_three_model_results}
\begin{tabular}{ccccc}
\hline\hline
Model &
$\Lambda_B^{\rm med}$ &
$\Lambda_B^{95}$ &
$\ln K$ &
$\chi_{\rm min}^2$\\
\hline
$\mathcal{M}_0$
& 0 & -- & 0 & 0.256\\
$\mathcal{M}_B$
& 0.455 & 0.543 & 0.520 & 0.151\\
$\mathcal{M}_{0B}$
& 0.328 & 0.498 & -0.260 & 0.152\\
\hline\hline
\end{tabular}
\end{table}

For the general model $\mathcal{M}_{0B}$,
the marginalized posterior distributions
give
\begin{equation}
\Lambda_B
=
0.328^{+0.192}_{-0.309}~{\rm GeV},
\label{eq:lattice_berry_posterior_interval}
\end{equation}
\begin{equation}
b=0.206^{+0.124}_{-0.195},
\label{eq:lattice_b_posterior_interval}
\end{equation}
and
\begin{equation}
\Lambda_0
=
1.531^{+0.062}_{-0.056}~{\rm GeV},
\label{eq:lattice_stiffness_posterior}
\end{equation}
where the quoted uncertainties correspond
to central $95\%$ credible intervals.

The one-sided upper limit on the
geometric scale is
\begin{equation}
\Lambda_B\lesssim0.498~{\rm GeV}
\qquad (95\%~{\rm credibility}).
\label{eq:lattice_finite_berry_bound}
\end{equation}

\begin{figure}[t]
\centering
\includegraphics[width=\columnwidth]
{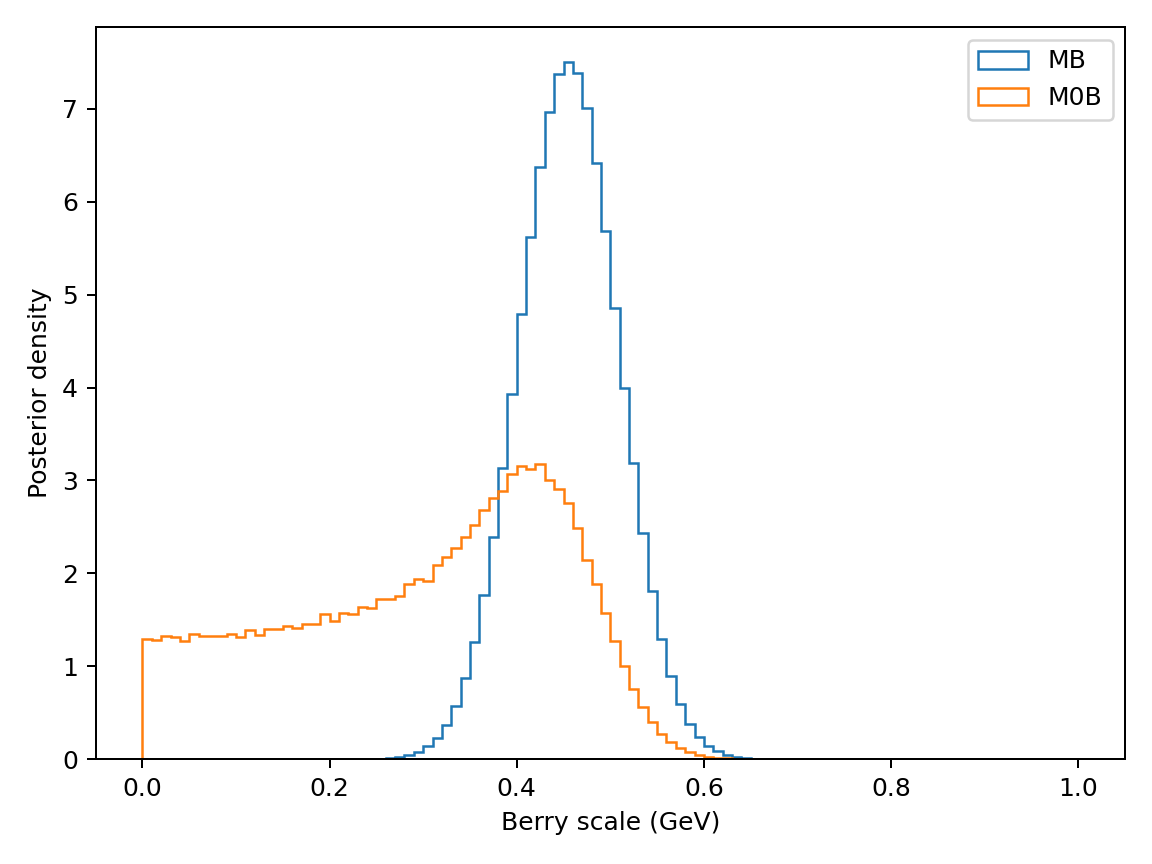}
\caption{Marginalized posterior distributions
of the geometric energy scale obtained
from the four lattice excitation energies.
The two curves correspond to the purely
geometric model $\mathcal{M}_B$ and the
general model $\mathcal{M}_{0B}$ containing
both static mixing and Berry curvature.}
\label{fig:lattice_finite_posterior}
\end{figure}

The marginalized distributions of
$\Lambda_B$ are shown in
Fig.~\ref{fig:lattice_finite_posterior}.

The small differences between the minimum
values of $\chi_k^2$ show that the available
energies can be reproduced by all three
models.

The corresponding Bayes factors are
not sufficiently large to discriminate
between the geometric and conventional
mixing mechanisms.

It is important to emphasize that the
finite-momentum analysis assumes a
matching between the spatial momentum
of the collective fluctuations and
the momentum of the lattice scalar
states.

The Berry-modified dispersion relation
is formulated in a particular collective
frame and is not automatically equivalent
to a Lorentz-invariant hadronic dispersion
relation.

A microscopic justification of this
finite-momentum matching remains necessary.
The zero-momentum spectral inequality
does not require this additional
assumption.

\subsection{Euclidean correlators and geometric mixing}

The excitation energies determine the
pole positions of the collective
propagator but do not completely
characterize its geometric structure.

Additional information is contained
in the off-diagonal propagator and
in the relative phases of the
collective eigenvectors.

For the inverse propagator in
Eq.~(\ref{eq:lattice_finite_propagator}),
the real-time collective propagator is
\begin{equation}
\mathscr{G}(\omega,\mathbf{k})
=
D^{-1}(\omega,\mathbf{k}).
\end{equation}

Its explicit form is
\begin{equation}
\mathscr{G}
=
\frac{1}{\det D}
\begin{pmatrix}
d & -u-i\omega\Lambda_B\\
-u+i\omega\Lambda_B & d
\end{pmatrix}.
\label{eq:lattice_full_propagator}
\end{equation}

Consequently,
\begin{equation}
\mathscr{G}_{21}-\mathscr{G}_{12}
=
\frac{2i\omega\Lambda_B}{\det D}.
\label{eq:lattice_antisymmetric_propagator}
\end{equation}

This relation exhibits an important
difference between conventional static
mixing and geometric mixing.

The static contribution is symmetric
under interchange of the collective
indices, whereas the Berry contribution
generates an antisymmetric component
that is odd in frequency.

After analytic continuation
$\omega=ip_4$, the Euclidean inverse
propagator becomes
\begin{equation}
D_E(p_4,\mathbf{k})
=
\begin{pmatrix}
d_E & u-p_4\Lambda_B\\
u+p_4\Lambda_B & d_E
\end{pmatrix},
\label{eq:lattice_euclidean_inverse}
\end{equation}
where
\begin{equation}
d_E=p_4^2+\Lambda_0^2+|\mathbf{k}|^2.
\end{equation}

Its determinant can be written as
\begin{equation}
\det D_E
=
(p_4^2+E_+^2)(p_4^2+E_-^2).
\end{equation}

The antisymmetric Euclidean propagator
therefore satisfies
\begin{equation}
\begin{split}
\mathscr{G}_{E,12}
-\mathscr{G}_{E,21}
={}&
\frac{2p_4\Lambda_B}{
(p_4^2+E_+^2)
(p_4^2+E_-^2)
}.
\end{split}
\label{eq:lattice_euclidean_antisymmetric}
\end{equation}

This component vanishes identically
when the projected Berry curvature
vanishes.

Equation~(\ref{eq:lattice_euclidean_antisymmetric})
provides a possible geometric diagnostic
that is not contained in the excitation
energies alone.

The same information can be examined
through the eigenvectors of the
collective inverse propagator.

At a pole $\omega=E_\alpha$, the
off-diagonal element can be written as
\begin{equation}
u+iE_\alpha\Lambda_B
=
R_\alpha e^{i\phi_\alpha},
\end{equation}
where
\begin{equation}
R_\alpha
=
\sqrt{u^2+E_\alpha^2\Lambda_B^2},
\end{equation}
and, for $u>0$,
\begin{equation}
\tan\phi_\alpha
=
\frac{E_\alpha\Lambda_B}{u}.
\label{eq:lattice_geometric_mixing_phase}
\end{equation}

The relative phase depends on the
excitation energy and therefore differs,
in general, between the two collective
modes.

For a more general stiffness matrix,
with diagonal entries
$\Lambda_F^2$ and $\Lambda_G^2$,
the magnitude of the mixing angle
satisfies
\begin{equation}
\tan 2\theta_\alpha
=
\frac{
2\sqrt{u^2+E_\alpha^2\Lambda_B^2}
}{
\Lambda_F^2-\Lambda_G^2
},
\label{eq:lattice_general_mixing_angle}
\end{equation}
with the appropriate choice of
eigenvector convention.

In the equal-diagonal realization,
the two components have equal
magnitudes, independently of the
value of the Berry curvature.

The geometric information is then
contained in their relative phase
rather than in the magnitude of
the mixing angle.

The lattice mixing angle reported
in Eq.~(\ref{eq:lattice_scalar_angle})
was extracted within a real
two-state mixing description.
It cannot therefore be directly
identified with the phase in
Eq.~(\ref{eq:lattice_geometric_mixing_phase}).

Likewise, the lattice mixing energy
$x_s$ is a parameter of a conventional
two-state Hamiltonian and should not
be identified directly with either
$u$ or $\Lambda_B$.

A quantitative comparison of the
spectral residues requires the
operator matching introduced in
Eq.~(\ref{eq:lattice_operator_matching}).

In particular, the lattice
correlation matrix takes the
schematic form
\begin{equation}
C_{ij}(p_4,\mathbf{k})
=
W_{ia}
\mathscr{G}_{E,ab}(p_4,\mathbf{k})
W_{jb}^{*}
+\cdots .
\label{eq:lattice_correlator_matching}
\end{equation}

The extraction of a geometric
antisymmetric component would
therefore require control of the
matching coefficients and the
symmetry properties of the retained
collective sector.

In particular, if time reversal
acts trivially on both collective
coordinates and the sector is
invariant under this symmetry,
the Berry term is forbidden, as
discussed in Sec.~V.

A nonvanishing curvature would
require a compatible realization
of time reversal, for example,
through a nontrivial action on
the retained sectors.

The existence of an antisymmetric
collective propagator should not
therefore be interpreted as an
automatic prediction of an
antisymmetric correlator between
two time-reversal-even physical
scalar operators.

To investigate the information
contained in the available mixed
correlator, we digitized the
normalized gluonic--fermionic
correlation function displayed
in Fig.~1 of
Ref.~\cite{GuiScalarMixing}.

The digitized data comprise
28 temporal points for each
of the two spatial momenta.

We consider the two-state spectral
representation
\begin{equation}
\begin{split}
C_{Gs}(\tau,\mathbf{k})
={}&
A_-(\mathbf{k})
\left[
e^{-E_-(\mathbf{k})\tau}
+
e^{-E_-(\mathbf{k})(T-\tau)}
\right]
\\
&+
A_+(\mathbf{k})
\left[
e^{-E_+(\mathbf{k})\tau}
+
e^{-E_+(\mathbf{k})(T-\tau)}
\right],
\end{split}
\label{eq:lattice_periodic_correlator}
\end{equation}
where
\begin{equation}
T=128a_t.
\end{equation}

The two excitation energies are
fixed to the published lattice
values, while the real spectral
amplitudes $A_\pm$ are determined
by weighted least squares.

The fit is therefore a conditional
reconstruction of the published
mixed correlator rather than an
independent determination of the
excitation energies.

For the temporal range
$\tau/a_t\geq5$, the fitted
amplitudes are given in
Table~\ref{tab:lattice_correlator_fit}.

\begin{table}[t]
\centering
\caption{Conditional two-state reconstruction
of the digitized normalized mixed correlator
for $\tau/a_t\geq5$. The excitation energies
are fixed to their published values.
The quoted degrees of freedom are nominal,
since the temporal covariance matrix is
not available.}
\label{tab:lattice_correlator_fit}
\begin{tabular}{ccccc}
\hline\hline
$\mathbf{n}$ & $A_-$ & $A_+$ &
$\chi^2$ & d.o.f.\\
\hline
$(0,0,0)$ & 0.3808 & -0.3226 & 4.98 & 23\\
$(0,0,1)$ & 0.2621 & -0.2639 & 2.37 & 23\\
\hline\hline
\end{tabular}
\end{table}

\begin{figure}[t]
\centering
\includegraphics[width=\columnwidth]
{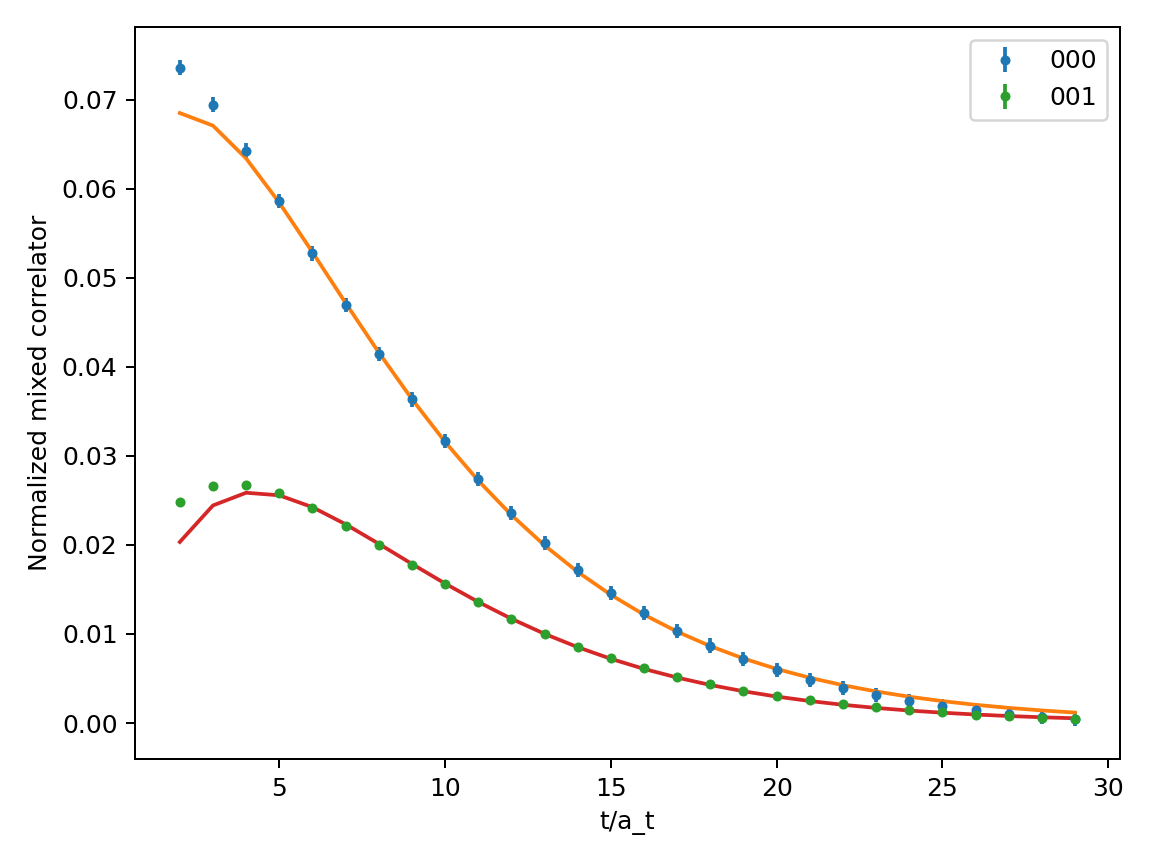}
\caption{Conditional reconstruction of the
normalized Euclidean mixed correlator
digitized from Ref.~\cite{GuiScalarMixing}.
The curves correspond to the two-state
spectral representation with the excitation
energies fixed to their published values
and independently fitted real amplitudes.
The fit uses temporal separations
$\tau/a_t\geq5$.}
\label{fig:lattice_mixed_correlator}
\end{figure}

The corresponding reconstruction is
displayed in
Fig.~\ref{fig:lattice_mixed_correlator}.

The reconstruction shows that the
two lowest scalar excitations provide
a satisfactory description of the
digitized mixed correlator over the
selected temporal range.

The small nominal values of $\chi^2$
should be interpreted cautiously,
since correlations between different
temporal separations have not been
included.

Moreover, the opposite signs of
the fitted amplitudes are not
specific to Berry-induced mixing.
They can also arise from conventional
two-state mixing.

The reconstructed correlator does
not therefore provide an independent
determination of $\Lambda_B$.

The main purpose of this analysis
is to establish the consistency
of the two-pole description and
to identify the additional
correlation observables that would
be required to distinguish the
geometric contribution.

In particular, access to the
unsymmetrized correlation matrix,
its covariance matrix, and the
operator overlaps would allow
a more detailed investigation
of the frequency-odd contribution
in Eq.~(\ref{eq:lattice_euclidean_antisymmetric}).

Such an investigation must also
respect the time-reversal and
reflection properties of the
physical lattice observables.

\subsection{Robustness of the geometric energy constraint}

The finite-momentum analysis developed
above assumes an isotropic collective
gradient matrix.

To investigate the sensitivity of
the inferred curvature scale to
this assumption, we now introduce
a general real symmetric gradient
matrix,
\begin{equation}
\frac{G}{I_\nu}
=
\begin{pmatrix}
g_1 & g_{12}\\
g_{12} & g_2
\end{pmatrix}.
\label{eq:lattice_general_gradient}
\end{equation}

We require
\begin{equation}
g_1>0,\qquad
g_2>0,\qquad
g_1g_2-g_{12}^2>0,
\end{equation}
which ensures the positivity of
the gradient contribution.

The finite-momentum inverse
propagator becomes
\begin{equation}
D(\omega,\mathbf{k})
=
\begin{pmatrix}
A-\omega^2 & U+i\omega\Lambda_B\\
U-i\omega\Lambda_B & D-\omega^2
\end{pmatrix},
\end{equation}
where
\begin{equation}
\begin{split}
A&=\Lambda_0^2+g_1|\mathbf{k}|^2,\\
D&=\Lambda_0^2+g_2|\mathbf{k}|^2,\\
U&=b\Lambda_0^2+g_{12}|\mathbf{k}|^2.
\end{split}
\label{eq:lattice_gradient_components}
\end{equation}

The characteristic equation is
\begin{equation}
\begin{split}
0={}&
\omega^4
-(A+D+\Lambda_B^2)\omega^2
\\
&+AD-U^2.
\end{split}
\end{equation}

Introducing
\begin{equation}
S=A+D+\Lambda_B^2,
\end{equation}
and
\begin{equation}
\begin{split}
\mathcal{R}
={}&
(A-D)^2
+2\Lambda_B^2(A+D)
\\
&+\Lambda_B^4+4U^2,
\end{split}
\end{equation}
the excitation energies are
\begin{equation}
E_\pm^2(\mathbf{k})
=
\frac{S\pm\sqrt{\mathcal{R}}}{2}.
\label{eq:lattice_general_gradient_spectrum}
\end{equation}

The isotropic realization is
recovered for
\begin{equation}
g_1=g_2=1,
\qquad
g_{12}=0.
\end{equation}

To investigate deviations from
this realization, we introduce
a dimensionless parameter $w$
and adopt independent uniform
priors
\begin{equation}
g_1,g_2\sim\mathcal{U}(1-w,1+w),
\end{equation}
together with
\begin{equation}
g_{12}=\rho\sqrt{g_1g_2},
\qquad
\rho\sim\mathcal{U}(-w,w).
\end{equation}

We consider
\begin{equation}
w=0,\;0.25,\;0.50,\;0.90.
\end{equation}

The largest value allows substantial
deviations from the isotropic
gradient realization while
preserving positivity.

In addition to the variation of
the gradient matrix, we investigate
two different prior measures for
the geometric energy scale.

The first corresponds to a
uniform prior in $\Lambda_B$,
\begin{equation}
\pi_1(\Lambda_B)
=
\frac{1}{B_{\rm max}},
\label{eq:lattice_uniform_B}
\end{equation}
for $0\leq\Lambda_B\leq B_{\rm max}$.

The second corresponds to a
uniform prior in $\Lambda_B^2$,
\begin{equation}
\pi_2(\Lambda_B)
=
\frac{2\Lambda_B}{B_{\rm max}^2},
\label{eq:lattice_uniform_B_squared}
\end{equation}
over the same interval.

These two measures assign different
prior weights to small values of
the geometric energy scale and
therefore provide a useful test
of the sensitivity of the inferred
constraint.

For each realization, the posterior
distribution and the Bayesian
evidence are evaluated using
$2^{20}$ scrambled Sobol points.

The results for
$B_{\rm max}=1~{\rm GeV}$ are
summarized in
Table~\ref{tab:lattice_robustness}.

\begin{table}[t]
\centering
\caption{Sensitivity of the inferred Berry
scale to the collective gradient matrix
and the prior measure for the general
model $\mathcal{M}_{0B}$.
The prior upper boundary is
$B_{\rm max}=1~{\rm GeV}$.
The energy scales are expressed in GeV.}
\label{tab:lattice_robustness}
\begin{tabular}{ccccc}
\hline\hline
$w$ & Prior &
Median &
$\Lambda_B^{95}$ &
$\ln K$\\
\hline
0    & $\Lambda_B$   & 0.3282 & 0.4983 & -0.2605\\
0.25 & $\Lambda_B$   & 0.3320 & 0.4989 & -0.2331\\
0.50 & $\Lambda_B$   & 0.3394 & 0.5002 & -0.1792\\
0.90 & $\Lambda_B$   & 0.3463 & 0.5009 & -0.1117\\
\hline
0    & $\Lambda_B^2$ & 0.3928 & 0.5166 & -0.7709\\
0.25 & $\Lambda_B^2$ & 0.3945 & 0.5170 & -0.7356\\
0.50 & $\Lambda_B^2$ & 0.3975 & 0.5177 & -0.6654\\
0.90 & $\Lambda_B^2$ & 0.3992 & 0.5171 & -0.5827\\
\hline\hline
\end{tabular}
\end{table}

\begin{figure}[t]
\centering
\includegraphics[width=\columnwidth]
{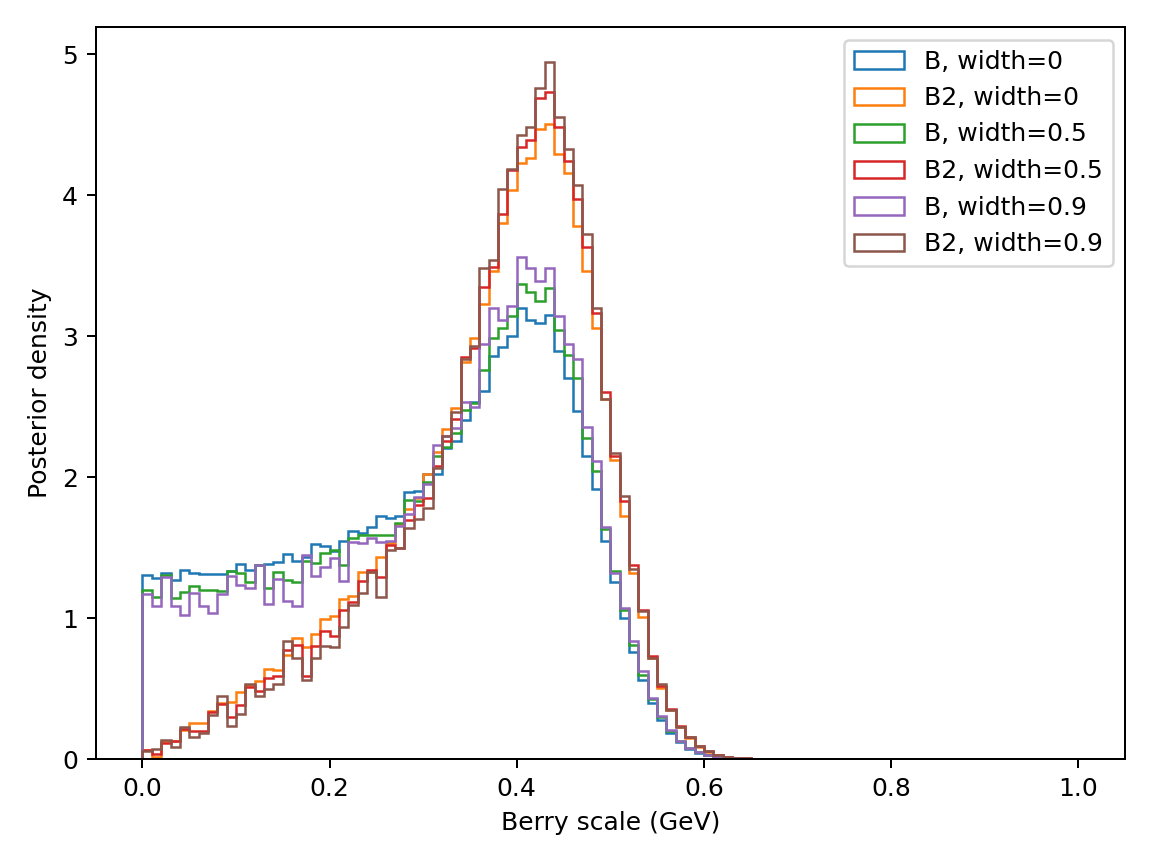}
\caption{Robustness of the marginalized
posterior distribution of the geometric
energy scale under variations of the
collective gradient matrix and the
Bayesian prior measure. The parameter
$w$ controls the allowed deviations
from the isotropic gradient realization.}
\label{fig:lattice_berry_robustness}
\end{figure}

The corresponding posterior
distributions are displayed in
Fig.~\ref{fig:lattice_berry_robustness}.

For a uniform prior in $\Lambda_B$,
the one-sided $95\%$ upper limit
varies only between
\begin{equation}
0.4983~{\rm GeV}
\leq
\Lambda_B^{95}
\leq
0.5009~{\rm GeV}.
\end{equation}

The variation is approximately
one half of one percent, despite
the substantial freedom allowed
in the collective gradient matrix.

For a uniform prior in
$\Lambda_B^2$, the corresponding
upper limits lie in the interval
\begin{equation}
0.5166~{\rm GeV}
\leq
\Lambda_B^{95}
\leq
0.5177~{\rm GeV}.
\end{equation}

The posterior median is more
sensitive to the choice of prior
measure than the upper limit.

This behavior is consistent with
the spectral degeneracy discussed
above: the data constrain the
maximum geometric contribution
more strongly than they determine
its preferred value.

Increasing the upper prior boundary
to $B_{\rm max}=2~{\rm GeV}$
leaves the inferred upper limits
essentially unchanged, although
the Bayesian evidence becomes
more unfavorable to the additional
curvature parameter.

The stability of the upper limit
has a direct analytical explanation.

The zero-momentum spectral
inequality,
\begin{equation}
\Lambda_B\leq E_+(\mathbf{0})
-E_-(\mathbf{0}),
\end{equation}
is independent of the collective
gradient matrix.

More generally, as demonstrated
in Sec.~V, the corresponding
identity for arbitrary positive
inertia and stiffness matrices is
\begin{equation}
\begin{split}
(E_+-E_-)^2
={}&
\frac{B_\nu^2}{\det I^{(\nu)}}
\\
&+
\left(
\sqrt{\lambda_1}
-\sqrt{\lambda_2}
\right)^2,
\end{split}
\label{eq:lattice_robustness_identity}
\end{equation}
where $\lambda_1$ and $\lambda_2$
are the eigenvalues of the
inertia-normalized stiffness
matrix.

The positivity of the second
contribution prevents the
geometric energy scale from
becoming arbitrarily large
while reproducing a fixed
spectral separation.

The numerical robustness of
the inferred upper limit is
therefore closely related to
the geometric structure of
the two-mode collective
Hamiltonian.

The Bayesian analyses performed
in this section are summarized
in Table~\ref{tab:lattice_final_bounds}.

\begin{table}[t]
\centering
\caption{Summary of the one-sided $95\%$
upper limits on the geometric energy
scale for the model containing both
static mixing and Berry curvature.
The analyses use overlapping lattice
information and should not be regarded
as independent measurements.}
\label{tab:lattice_final_bounds}
\begin{tabular}{lc}
\hline\hline
Analysis & $\Lambda_B^{95}$ (MeV)\\
\hline
Zero-momentum masses & 511\\
Finite-momentum spectrum & 498\\
General gradient matrix & 501\\
Uniform prior in $\Lambda_B^2$ & 518\\
\hline\hline
\end{tabular}
\end{table}

A conservative summary of these
results is
\begin{equation}
\Lambda_B\lesssim520~{\rm MeV}
\qquad (95\%~{\rm credibility}),
\label{eq:lattice_final_berry_bound}
\end{equation}
within the general collective
model and the range of prior
measures investigated here.

This is not a universal bound
on the Berry curvature of QCD.
It constrains the inertia-normalized
projection of the curvature onto
the two-dimensional collective
configuration space, conditional
on the adopted spectral matching.

Restoring $\hbar$, the corresponding
constraint reads
\begin{equation}
\frac{\hbar|B_\nu|}
{\sqrt{\det I^{(\nu)}}}
\lesssim520~{\rm MeV}.
\label{eq:lattice_final_geometric_bound}
\end{equation}

Using the pullback of the Berry
curvature introduced in Sec.~V,
this can be expressed as
\begin{equation}
\begin{split}
\frac{\hbar}{\sqrt{\det I^{(\nu)}}}
\left|
\mathcal{F}_{IJ}^{(\nu)}
\frac{\partial A^I}{\partial P_+}
\frac{\partial A^J}{\partial P_-}
\right|_{P=P^{(0)}}
\\
\lesssim520~{\rm MeV}.
\end{split}
\label{eq:lattice_final_pullback_bound}
\end{equation}

The lattice analysis consequently
provides a quantitative constraint
on a particular geometric projection
of the infrared gauge configuration
space.

The available data do not establish
that this projection is nonvanishing.
The Bayesian model comparison remains
compatible with a purely conventional
static mixing mechanism.

Nevertheless, the analysis identifies
the spectral separation and the
frequency-odd part of the collective
propagator as complementary observables
for investigating the geometric
structure of the infrared sector.

The former constrains the maximum
magnitude of the geometric contribution,
whereas the latter could, under an
appropriate operator matching and
symmetry realization, distinguish it
from conventional static mixing.

The present results must also be
interpreted in view of the limitations
of the underlying lattice calculation,
which involves a single anisotropic
ensemble with one dynamical quark
flavor.

A continuum extrapolation, an
investigation of the quark-mass
dependence, and access to the
complete correlation matrix would
be required to establish a more
general constraint applicable
to physical QCD.

Finally, the geometric energy scale
$\Lambda_B$ should be distinguished
from the infrared matching scale
$\Lambda_{\rm IR}$ inferred from
the torelon energies in
Sec.~\ref{sec:torelon}.

The latter characterizes the
normalization of the energy of
extended dressed configurations,
whereas $\Lambda_B$ characterizes
the geometric contribution to
the splitting of collective
excitations around the reconstructed
vacuum.

Their possible relation through
the infrared renormalization-group
evolution of the collective
coefficients remains an open
dynamical question.

\section{Conclusions}

We have investigated the infrared dynamics of QCD
within a Born--Oppenheimer--Berry framework in which
the geometric response of fast quark and gluon degrees
of freedom is retained through a non-Abelian Berry
connection. Its curvature modifies the canonical
algebra of the chromoelectric fields,
\begin{equation}
[E_I,E_J]=i\mathcal F_{IJ},
\end{equation}
giving rise to a structure analogous to the magnetic
algebra of the Landau problem.

Within a scale-covariant infrared regime, the
renormalization-group analysis yields anomalous
dispersion relations,
\begin{equation}
\epsilon_\pm(k,\mu)
\sim
\hbar\mu^{\gamma_\pm}|k|^{1-\gamma_\pm}.
\end{equation}
For $\gamma_\pm>1$, the energy of an extended
dressed configuration diverges with its spatial
extent, providing a geometric criterion for
confinement without introducing a phenomenological
confining potential.

The renormalization-group structure motivates the
introduction of two geometric gluon condensates
associated with the eigenbranches of the dressing
matrix. Their scale evolution is related to that
of the collective excitation energies through
renormalization-group invariant combinations.
We have established the conditions under which
the corresponding dressed Hilbert-space sectors
are preserved by the Berry transport and the
effective Hamiltonian.

Using these condensates as collective variables,
we have constructed a Landau--Ginzburg description
of the infrared vacuum. The positivity of the
stiffness and inertia matrices ensures local
stability and a finite collective excitation gap
for finite projected Berry curvature.

Within the quadratic two-mode approximation,
the Berry curvature redistributes the excitation
energies while preserving their product,
\begin{equation}
E_+E_-
=
\hbar^2
\sqrt{\frac{\det K^{(\nu)}}{\det I^{(\nu)}}}.
\end{equation}
Their spectral separation satisfies
\begin{equation}
\begin{split}
(E_+-E_-)^2
={}&
\left(\Lambda_B^{(\nu)}\right)^2\\
&+\hbar^2
\left(\sqrt{\lambda_1}-\sqrt{\lambda_2}\right)^2,
\end{split}
\end{equation}
where $\lambda_1$ and $\lambda_2$ are the eigenvalues
of the inertia-normalized stiffness matrix and
\begin{equation}
\Lambda_B^{(\nu)}
=
\frac{\hbar|B_\nu|}
{\sqrt{\det I^{(\nu)}}}
\end{equation}
defines the geometric infrared energy scale.
Consequently,
\begin{equation}
\Lambda_B^{(\nu)}
\leq E_+-E_-.
\end{equation}
This inequality provides a direct connection between
the projected Berry curvature and spectroscopic
observables within the collective model.

A complementary description has been developed
through a positive Berry-covariant Hamiltonian,
\begin{equation}
H_{\mathrm{IR}}^{(\nu)}
=
Q_\nu^\dagger Q_\nu.
\end{equation}
The radial Riccati reconstruction relates the
uniform strict logarithmic concavity of the
dressed ground-state density to the existence
of a finite excitation gap.
For the class of vacuum profiles considered here,
we obtain the analytical bound
\begin{equation}
\Delta_J^{\mathrm{rad}}
\geq
\frac{2a\hbar^2}{I_\nu}>0,
\end{equation}
independently of the deformation parameter $\xi$.

In the Gaussian limit, the dimensionless radial
spectrum is obtained exactly,
\begin{equation}
\varepsilon_{nJ}(0)=4n,
\qquad n=0,1,2,\ldots.
\end{equation}
For positive values of $\xi$, the numerical spectrum
exhibits approximately Regge-like patterns.
Their identification with physical Regge trajectories
requires a common energy normalization and physical
spin assignments for the angular sectors.
The continuum pure Yang--Mills spectrum provides
a reference for this spectral organization rather
than a quantitative determination of full QCD
parameters.

The infrared scaling of extended dressed
configurations has been investigated using lattice
torelon energies. Within the adopted phenomenological
matching, the Bayesian analysis yields
\begin{equation}
\gamma=1.845^{+0.314}_{-0.335},
\qquad (95\%\ \mathrm{credibility}),
\end{equation}
and an approximate infrared matching scale
\begin{equation}
\Lambda_{\mathrm{IR}}\simeq228\,\mathrm{MeV}.
\end{equation}
The inferred exponent lies within the confining
regime and is compatible with linear confinement.
The Bayesian evidence does not favor a departure
from the linear realization $\gamma=2$.

Using scalar excitation energies from lattice QCD
with one dynamical quark flavor, we have obtained
a conservative upper bound on the geometric
infrared energy scale,
\begin{equation}
\Lambda_B\lesssim520\,\mathrm{MeV},
\qquad (95\%\ \mathrm{credibility}),
\end{equation}
within the collective model and prior measures
considered here.
The bound remains relatively stable under variations
of the collective gradient matrix and Bayesian
prior measures.
The available spectroscopic data, however, do not
establish a nonvanishing Berry curvature and remain
compatible with conventional static mixing.

The projected Berry curvature also generates a
frequency-odd antisymmetric contribution to the
collective propagator.
Under an appropriate operator matching and symmetry
realization, this contribution provides a possible
means of distinguishing geometric from static
mixing beyond the information contained in the
excitation energies.
The available Euclidean mixed correlators are
compatible with a two-state spectral description
but do not independently resolve this distinction.

The two infrared scales obtained in this work,
\begin{equation}
\Lambda_{\mathrm{IR}}\simeq228\,\mathrm{MeV},
\qquad
\Lambda_B\lesssim520\,\mathrm{MeV},
\end{equation}
characterize different aspects of the infrared
dynamics: the energy of extended dressed
configurations and the geometric contribution to
the splitting of collective excitations.
Their relation to each other and to
$\Lambda_{\mathrm{QCD}}$ remains to be determined.

The present construction establishes conditions
for geometric confinement and finite collective
excitation gaps, rather than a proof of confinement
or of a mass gap for the complete physical spectrum
of QCD.
The microscopic determination of the projected
Berry curvature and collective inertia, their
renormalization-group evolution, and their matching
to gauge-invariant lattice observables constitute
natural extensions of this work.
\acknowledgments
\noindent
 This work was initiated during a visit to the Department
of Physics at the Technical University of Munich (TUM),
made possible by the generous support of the Alexander
von Humboldt Foundation.
I am grateful to Professor Nora Brambilla for her warm
hospitality.
This research was supported by DICYT (USACH) under
Grant No.~042531GR\_REG.

\end{document}